\documentclass[11pt]{article}

\newif\ifdraft
\draftfalse          \usepackage[utf8]{inputenc}
\usepackage[T1]{fontenc}
\usepackage{lmodern}
\usepackage[margin=1in,marginparwidth=0.75in,marginparsep=0.1in]{geometry}
\usepackage{amsmath,amssymb,amsthm,mathtools}
\usepackage{etoolbox}
\usepackage{booktabs}
\usepackage{array}
\usepackage{enumitem}
\usepackage{xcolor}
\usepackage{microtype}
\usepackage[numbers,sort&compress]{natbib}
\usepackage[hypertexnames=false,colorlinks=true,linkcolor=blue!60!black,citecolor=green!40!black,urlcolor=blue!60!black]{hyperref}
\usepackage[capitalise,noabbrev,nameinlink]{cleveref}
\usepackage{thm-restate}

\setlist{itemsep=2pt,topsep=4pt}

\theoremstyle{plain}
\newtheorem{theorem}{Theorem}[section]
\newtheorem{lemma}[theorem]{Lemma}
\newtheorem{proposition}[theorem]{Proposition}
\newtheorem{corollary}[theorem]{Corollary}
\newtheorem{conjecture}[theorem]{Conjecture}
\newtheorem{fact}[theorem]{Fact}
\theoremstyle{definition}
\newtheorem{definition}[theorem]{Definition}
\newtheorem{example}[theorem]{Example}
\theoremstyle{remark}
\newtheorem{remark}[theorem]{Remark}

\AtBeginEnvironment{proof}{\setcounter{claim}{0}}
\crefname{claim}{Claim}{Claims}
\crefname{fact}{Fact}{Facts}
\numberwithin{equation}{section}

\newcommand{\R}{\mathbb{R}}

\newcommand{\eps}{\varepsilon}
\newcommand{\one}{\mathbf{1}}
\newcommand{\T}{\mathsf{T}}
\newcommand{\defeq}{\coloneqq}
\DeclarePairedDelimiter{\ceil}{\lceil}{\rceil}
\DeclarePairedDelimiter{\floor}{\lfloor}{\rfloor}

\newcommand{\ALG}{\mathrm{ALG}}
\newcommand{\OPT}{\mathrm{OPT}}
\newcommand{\cs}{c^{*}}                  \newcommand{\OB}{\mathrm{OB}}                      \newcommand{\Tab}{\mathcal{T}}           \newcommand{\Cp}{C_p}
\newcommand{\Bp}{B_p}
\DeclareMathOperator{\ratio}{ratio}
\newcommand{\PD}{\textnormal{\textsc{PhaseDouble}}}
\newcommand{\DM}{\textnormal{\textsc{Double}}}        

\newcommand{\todo}[1]{}
\newcommand{\intid}[1]{}
 
\title{Multislope Ski Rental: The Deterministic Ratio Tends to~$4$,\\ and How Fast}
\author{Tylor Meng\\[2pt] \small Department of Computer Science, University of Toronto\\
  \small\texttt{tylor@cs.toronto.edu}}
\date{\ifdraft Draft of \today\else December 2026\fi}
\hypersetup{pdftitle={Multislope Ski Rental: The Deterministic Ratio Tends to 4, and How Fast},pdfauthor={Tylor Meng}}

\begin{document}
\maketitle

\begin{abstract}
In multislope ski rental, a player facing a demand of unknown duration chooses among $k$ options, each with a one-time price and a cost per unit time, and may upgrade at any moment.
We study $v_k$, the best competitive ratio that a deterministic algorithm can guarantee on every instance with $k$ options.
For an unbounded number of options this ratio has been known for two decades to lie between $(5+\sqrt5)/2\approx3.618$ and $4$, and it has remained open which bound is tight.
We show that $\sup_kv_k=4$, as Damaschke suggested, by a reduction to online bidding; consequently the optimal deterministic ratio of the general power-down problem of Augustine, Irani and Swamy is also exactly $4$.
For $n+1$ options we prove $(2\ln2+o(1))/n\le4-v_{n+1}\le12.71\,n^{-2/3}$, where previously the gap was only known to lie between $2^{-n+1}$ and a positive constant.
We then characterize $v_{n+1}$ exactly as the value of a one-dimensional level-bidding game, and reduce the game to a spectral formula: $v_{n+1}=1+\max_p\rho(C_p)$, where $p$ ranges over a Catalan family of predecessor tables and $C_p$ is an explicit nonnegative integer matrix.
This yields the exact values of $v_k$ for $5\le k\le13$, shows that a conjecture of Fujiwara et al.\ on the exact value of $v_k$ holds for $3\le k\le13$ and fails for every $k\ge14$, and gives certified lower bounds for $k$ up to $1201$.
\end{abstract}
 
\section{Introduction}\label{sec:intro}

In the classical ski rental problem, a player who does not know how long a resource will be needed must decide when to stop renting it and buy it instead.
The best deterministic competitive ratio is $2$ \cite{KMRS88}.
The \emph{multislope ski rental} problem (MSSR) \cite{LPR08,LPR12} offers the player, besides renting and buying, intermediate options that combine an initial fee with a lower per-time fee, much like leasing.
The same problem had appeared earlier as dynamic power management for devices with several sleep states, in the additive case \cite{ISG03} and in general \cite{AIS08}, and as the static case of capital investment \cite{ABFFLR99,D03}.
This paper asks how large the best deterministic competitive ratio of an instance can be in the worst case over instances.

We consider the static problem: a demand of unit rate stops at an unknown time, and the player knows all options in advance.
There are $k$ options: option $i$ has a one-time price $b_i$ and a running cost $r_i$ per unit time, and renting ($b_0=0$, $r_0=1$) is one of them.
In the general model of \cite{FKF16,FSYY20}, switching from option $i$ to option $j>i$ costs a fee $b_{i,j}$ with $b_j-b_i\le b_{i,j}\le b_j$, subject to further consistency conditions.
The two extremes are the \emph{non-additive} (or investment) case $b_{i,j}=b_j$, where every purchase is paid in full, and the \emph{additive} case $b_{i,j}=b_j-b_i$.
Cheaper switches never make an instance harder, so the worst case is approached by non-additive instances \cite[Lemma~7]{FKF16}, while additive instances never force a ratio above $2$ \cite[Thms~6--7]{FKF16}.
We therefore work with non-additive instances: the player may buy any option at any time, pays its full price, and always runs the owned option of smallest rate.
We write $v_k$ for the best competitive ratio that a deterministic online algorithm can guarantee on every instance with $k$ options.
It is the same in the non-additive and in the general model, namely the competitive ratio of the ``$k$-slope ski-rental problem'' of \cite{FKF16,FSYY20} (\cref{prop:general-fees}).
Throughout, $n\defeq k-1$ is the number of options other than renting.
We state formulas in terms of $n$, as in \cite{FSYY20}, and specific values in terms of $k$, as in \cite{FKF14}.
\Cref{sec:prelim} gives the formal definitions.

\paragraph{An unbounded number of options.}
For an unbounded number of options, the best known bounds have been $(5+\sqrt5)/2\approx3.618$ and $4$ for two decades.
The upper bound $4$ is attained by doubling algorithms \cite[Thm~1]{BCN00}, \cite[Thm~2]{D03}.
The lower bound is due to Damaschke \cite[Thm~3]{D03}.
Both were proved for other problems and apply directly to MSSR \cite[Sec.~1.2]{FSYY20}.
Each side has been suggested to be tight.
Damaschke remarked that the true value might be $4$, that is, that his algorithm \DM{} might be optimal, and he left this as an open problem \cite[Sec.~2]{D03}.
Fujiwara et al.\ expected the opposite, as a consequence of a conjecture for a fixed number of options described next.

\paragraph{A fixed number of options.}
Ski rental gives $v_2=2$, and Fujiwara, Kitano and Fujito determined $v_3\approx2.47$ and $v_4\approx2.75$ exactly \cite[Thms~2--3]{FKF16}.
Fujiwara, Konno and Fujito extended Damaschke's construction to every fixed number of options \cite{FKF14}.
They obtained lower bounds of approximately $2.95$, $3.08$ and $3.18$ for $k=5,6,7$, and for every $k$ a value below $(5+\sqrt5)/2$ \cite[Thm~2 and Table~2]{FKF14}.
Since these bounds match the exact values for $k=3,4$, Fujiwara et al.\ conjectured that they are exact, or nearly so, for every $k$ \cite[Sec.~1.1]{FKF14}; Conjecture~1 of \cite{FSYY20} states exact equality.
As all the bounds lie below $(5+\sqrt5)/2$, this conjecture would make Damaschke's lower bound tight for an unbounded number of options, as \cite[Sec.~5]{FKF14} explicitly conjecture.
On the upper side, Fujiwara, Shibusawa, Yamamoto and Yamamoto showed $v_{n+1}<4-2^{-n+1}$ for $n\ge4$, the first bound below $4$ for each fixed number of options beyond the exactly known cases \cite[Sec.~3]{FSYY20}.

\subsection{Our results}\label{sec:results}

Our first result settles the unbounded case in the direction suggested by Damaschke.

\begin{restatable}[Static $4$]{theorem}{thmstaticfour}\label{thm:static4}
For every $\eps>0$ there is a static non-additive instance of multislope ski rental on which every deterministic online algorithm has competitive ratio greater than $4-\eps$.
Consequently $\sup_kv_k=4$: the optimal deterministic competitive ratio of multislope ski rental with an unbounded number of options is exactly~$4$, in the non-additive model and in the general model of \cite{FKF16,FSYY20}.
\end{restatable}

For a fixed number of options we show that the gap $4-v_{n+1}$ lies between order $n^{-1}$ and order $n^{-2/3}$.

\begin{restatable}[Upper bound]{theorem}{thmupper}\label{thm:upper}
For every $n\ge1$,
\[
  v_{n+1}\;\le\;2+2\cdot2^{-1/n}\;=\;4-2\bigl(1-2^{-1/n}\bigr)\;=\;4-\frac{2\ln2+o(1)}{n}.
\]
\end{restatable}

\begin{restatable}[Lower bound]{theorem}{thmlower}\label{thm:lower}
For every $n\ge1$ and every integer $N\ge3$, with $R_N\defeq4\cos^2(\pi/N)$,
\[
  v_{n+1}\;\ge\;R_N^{\,1-(N-2)/(2n)} .
\]
Consequently
\[
  v_{n+1}\;\ge\;4-12\Bigl(\frac{\pi\ln2}{2n}\Bigr)^{2/3}\;=\;4-\frac{12.70\ldots}{n^{2/3}} .
\]
\end{restatable}

\begin{restatable}{corollary}{corgap}\label{cor:gap}
For every $n\ge1$,
\[
  \frac{2\ln2+o(1)}{n}\;=\;2\bigl(1-2^{-1/n}\bigr)\;\le\;4-v_{n+1}\;\le\;12\Bigl(\frac{\pi\ln2}{2n}\Bigr)^{2/3}\;=\;\frac{12.70\ldots}{n^{2/3}}.
\]
\end{restatable}

Previously the best known bounds on the gap $4-v_{n+1}$ were exponentially small in $n$ on one side \cite{FSYY20} and did not tend to $0$ on the other.
\Cref{thm:static4} follows from an embedding of every finite instance of online bidding into multislope ski rental, together with the lower bound $4$ for online bidding \cite{CKNY08}.
\Cref{thm:lower} applies the embedding to geometric thresholds and counts the bids exactly with the ``maximal reach'' of a doubling search on a line \cite{HIKL99,LOS01,BDD15}.
\Cref{thm:upper} analyzes a doubling strategy whose phase is chosen as in \cite{ABDS24}.

\paragraph{Exact values.}
We then characterize $v_k$ exactly.
\Cref{thm:exact} shows that $v_{n+1}=W_n$, where $W_n$ is the value of a one-dimensional \emph{level-bidding game} on $n$ points, and that the worst case is approached by scale-separated instances.
\Cref{thm:spectral} turns the game into a finite problem: $v_{n+1}=1+\max_p\rho(\Cp)$, where $p$ ranges over a Catalan family of \emph{predecessor tables} and $\Cp$ is an explicit nonnegative integer matrix.
In particular $v_k$ is an algebraic integer, and it is strictly increasing in $k$ (\cref{cor:length-n}).
This yields the first new exact values since \cite{FKF16}.

\begin{restatable}[Exact values]{corollary}{corexact}\label{cor:exact}
For $3\le k\le13$, $v_k=1+x_k$, where $x_k$ is the largest real root of an explicit irreducible monic integer polynomial $f_k$ of degree at most $13$ (\cref{tab:exact}); for example $v_5=2.9478\ldots$, $v_7=3.1812\ldots$ and $v_{13}=3.4432\ldots$.
The cases $k=3,4$ recover \cite{FKF16}; the cases $5\le k\le13$ show that the lower bounds of \cite{FKF14} are tight there.
\end{restatable}

The construction of \cite{FKF14} turns out to be the Perron vector of the simplest predecessor table (\cref{prop:fkf-lag1}).
So Conjecture~1 of \cite{FSYY20}, that the lower bounds of \cite{FKF14} are the exact values, holds for $3\le k\le13$.
On the other hand, explicit tables beat the construction of \cite{FKF14} for $14\le k\le24$, and the one for $k=24$ already exceeds $(5+\sqrt5)/2$, which bounds all values of the construction; since $v_k$ is nondecreasing, the conjecture fails for every $k\ge14$ (\cref{cor:fkf}).
The certified lower bounds of \cref{thm:records} also exceed $(5+\sqrt5)/2$ from $k=24$ on.
Finally, \cref{cor:powerdown} transfers \cref{thm:static4} to the general power-down problem of Augustine, Irani and Swamy~\cite{AIS08}: together with the known upper bound \cite{LPR08,FKF16}, its optimal deterministic competitive ratio over all systems is exactly~$4$.

\subsection{Techniques}\label{sec:techniques}

\paragraph{Forcing and online bidding.}
All our lower bounds use \emph{scale-separated} instances, in which option $i$ has price $d_i$ and rate $\lambda^i$ with $\lambda\to0$ (\cref{def:scale-sep}).
Each rate is negligible next to the previous one, so the adversary can force upgrades: an algorithm that has not bought an option $\ge i$ by time $T_i=4d_i/\lambda^{i-1}$ has paid rent at least $4d_i$, while $\OPT(T_i)\le(1+4\lambda)d_i$ (\cref{lem:forcing}).
Read the prices of the options to which an algorithm successively upgrades as bids in online bidding \cite{CKNY08}, with thresholds $d_1,\dots,d_n$.
By time $T_i$ the algorithm has paid, in full, every bid up to the first one that covers $d_i$, while $\OPT(T_i)$ is at most $(1+4\lambda)d_i$.
So every algorithm with ratio below $4/(1+4\lambda)$ on the instance yields a bidding strategy for the thresholds $D$ with almost the same ratio (\cref{prop:embedding}), and \cref{thm:static4} follows from the lower bound $4$ for online bidding on the thresholds $1,\dots,n$ \cite[Thm~2(a)]{CKNY08}.
Non-additivity enters only here: each upgrade is paid in full.

\paragraph{Maximal reach.}
For a fixed number of options we use geometric thresholds $1,c,\dots,c^{n-1}$.
The threshold just above a bid $x_j$ is then $cx_j$, so a bidding strategy with ratio $r$ satisfies $x_1+\dots+x_{j+1}\le rc\,x_j$ (\cref{lem:geometric}).
At a ratio $R=rc<4$, how many bids can such a sequence make, and how fast can they grow?
This is the ``maximal reach'' of doubling strategies for searching on a line with a bounded target distance \cite{HIKL99,LOS01,BDD15}.
At $R=R_N=4\cos^2(\pi/N)$ with $N\ge4$ there are at most $N-2$ bids, and the last is at most $R^{(N-4)/2}\le2^{N-4}$ times the first (\cref{lem:reach}).
So the bids cannot cover the range $[1,c^{n-1}]$ once $c>2^{(N-2)/n}$, and the geometric grid loses only the factor $c$.
Balancing the two losses $1-R_N/4\approx\pi^2/N^2$ and $c-1\approx(N-2)\ln2/n$ at $N\approx n^{1/3}$ gives the gap $n^{-2/3}$ of \cref{thm:lower}; a count of order $1/\delta$ of the bids at ratio $4(1-\delta)$ would give only $n^{-1/2}$ (\cref{rem:exponent}).

\paragraph{Choosing the phase.}
The upper bound analyzes doubling in terms of the levels of $\OPT$ rather than time.
\PD$(\psi)$ fixes the target levels $Y_m=e^\psi2^m$ and, when $\OPT$ reaches $Y_{m-1}$, buys the option that $\OPT$ uses at level $Y_m$.
The usual analysis bounds the cost so far by $2Y_{m-1}$ and the new price by $Y_m=2Y_{m-1}$, which gives $4$.
In fact the new price is at most $Y_me^{-\alpha_m}$, where the \emph{margin} $\alpha_m$ measures how far $Y_m$ lies above the largest breakpoint level of $\OPT$ below it.
Since $\OPT$ has at most $n$ breakpoints, some phase $\psi$ has all margins at least about $\ln2/n$ at once, by the circle argument of Angelopoulos et al.\ for contract scheduling with several predictions \cite{ABDS24}; this gives \cref{thm:upper}.

\paragraph{A level-bidding game.}
For the exact value we describe algorithms by levels of $\OPT$ as well.
A strategy specifies the levels $y_0\le y_1\le\dots$ of $\OPT$ at which it buys and the options it buys.
Its ratio is the maximum of the terms $(A_m+z_m)/y_{m-1}$, where $A_m$ is the sum of the levels so far and $z_m$ is the level at which the purchased option becomes optimal, with $z_m\le y_m$ for $m<M$ (\cref{def:wgame}).
This is online bidding, except that the successful round pays $z_m$ instead of $y_m$.
A strategy for the breakpoint levels of an instance can be run on that instance with at most its ratio.
Conversely, on a scale-separated instance, the price of each upgrade together with the rent paid until the next one is enough to pay for a level of the game, so every algorithm induces a strategy with almost the same ratio; hence $v_{n+1}=W_n$ (\cref{thm:exact}).
For a given set of levels and a given ratio, the game is decided by a monotone dynamic program with a scalar history (\cref{lem:dp}).

\paragraph{Predecessor tables and Perron--Frobenius.}
When the dynamic program fails, the least histories along earliest feasible predecessors satisfy a system of linear inequalities indexed by a \emph{table}, a nondecreasing integer sequence $p$ with $p(j)<j$; the tables of each length are counted by a Catalan number.
Taking the inequalities with equality turns each table into an eigenvalue problem for a nonnegative integer matrix $\Cp$.
A nonnegative left eigenvector shows that failure at ratio $1+\mu$ forces $\rho(\Cp)\ge\mu$, and conversely the Perron vector of $\Cp$ is a set of levels $D_p$ with $W(D_p)\ge1+\rho(\Cp)$ (\cref{thm:spectral}).
The exact values for $k\le13$ follow from the characteristic polynomial of the lag-1 table $p(j)=j-1$ and rational Collatz--Wielandt certificates for all other tables ($82{,}499$ for $k=13$), and the certified bounds for large $k$ from a local search over tables followed by integer Collatz--Wielandt certificates.
The recursion of \cite{FKF14} solves the eigenvalue equations of the lag-1 table, and this table is the maximizer up to $k=13$, so their bounds are tight there; for $14\le k\le24$, a table that moves the predecessors one step further back in the middle has a larger spectral radius, and from $k=24$ on $v_k$ exceeds every value of their construction.

\subsection{Related work}\label{sec:related}

\paragraph{Multislope ski rental and power-down.}
Borodin and Pankratov list the best deterministic and randomized competitive ratios of non-additive capital investment and multislope ski rental as an open problem \cite[Ch.~8, Open Problem~1]{BP}; \cref{thm:static4} settles the deterministic question for multislope ski rental.
For randomized algorithms the worst case over instances is $e$.
Lotker, Patt-Shamir and Rawitz gave an $e$-competitive randomized algorithm for non-additive instances \cite{LPR08,LPR12}, and Azar, Cohen and Roytman showed that no randomized algorithm is better than $e$-competitive, already when all options are available from the start \cite{ACR17}.
Their instances, with slowly growing prices and very fast decreasing rates, resemble our scale-separated instances; their argument is an LP-duality bound for randomized algorithms and does not involve online bidding.
For a given instance, Augustine, Irani and Swamy \cite{AIS08} showed how to compute a deterministic strategy whose competitive ratio is within any prescribed additive $\eps$ of the best possible; we ask how large this best ratio can be.
The additive model includes dynamic power management with several sleep states \cite{ISG03}, and its worst case is $2$, as in ski rental \cite[Thms~6--7]{FKF16}.

\paragraph{Doubling, search and contract scheduling.}
Chrobak et al.\ \cite{CKNY08} formalized online bidding, a folklore problem that abstracts doubling arguments; its optimal deterministic and randomized ratios are $4$ and $e$ \cite[Thms~1--2]{CKNY08}.
For $n\ge4$, the upper bound of Fujiwara et al.\ for $n+1$ options is $\min_{x>1}(1+x+\dots+x^n)/x^{n-1}$ \cite[Thm~1]{FSYY20}.
This is also the optimal deterministic ratio of online bounded bidding with parameter $n+1$, the variant of online bidding in which only the $n+1$ largest bids are charged; Paulus, Ye and Zhang \cite{PYZ09} determined it in the language of online-list batch scheduling (see \cite[Sec.~1]{EL10}).
Hipke et al.\ \cite{HIKL99} determined the maximal reach of a search strategy on a line with a given competitive ratio, López-Ortiz and Schuierer \cite{LOS01} gave asymptotically tight bounds for searching on $m$ rays when the target distance is bounded, and Bose, De Carufel and Durocher \cite{BDD15} characterized the optimal strategy when the distance lies in a known interval; \cref{lem:reach} is the bidding form of these results.
Angelopoulos and Kamali \cite{AK23} studied contract scheduling with a predicted interruption time, and Angelopoulos et al.\ extended this to a set of $k$ predicted times, for which the best consistency of a $4$-robust schedule is at most $2^{2-1/k}$, with equality for some sets \cite[Cor.~11]{ABDS24}; their choice of a phase on a circle is the argument behind \cref{lem:phase}.

\paragraph{Capital investment.}
In capital investment \cite{ABFFLR99}, options may appear over time, and multislope ski rental is the case in which all of them are available from the start \cite[Secs.~1--2]{D03}.
Azar et al.\ gave a $(4+2\sqrt2)$-competitive deterministic algorithm for the convex case \cite[Thm~3.1]{ABFFLR99}, and the bounds of Damaschke \cite{D03} were proved for special cases of this problem.
By \cref{thm:static4}, no deterministic algorithm for capital investment is better than $4$-competitive.

\paragraph{Use of AI tools.}
This work was carried out with substantial help from large language models, Claude (Anthropic) through Claude Code and GPT-6 (OpenAI) through Codex, which searched the literature, proposed constructions and proofs, checked them as independent referees, carried out the computations, and helped draft the text.
The author has checked all proofs by hand, apart from the computations, which the ancillary scripts reproduce, and takes full responsibility for the content.

\paragraph{Organization.}
\Cref{sec:prelim} fixes the model.
\Cref{sec:unbounded} proves \cref{thm:static4} and its consequence for power-down.
\Cref{sec:bounds} proves the bounds for a fixed number of options.
\Cref{sec:exact} introduces the level-bidding game and proves $v_{n+1}=W_n$.
\Cref{sec:spectral} proves the spectral formula and derives the exact values and certified bounds.
\Cref{sec:further} concludes with open problems.
 \section{Preliminaries}\label{sec:prelim}

\subsection{The model}\label{sec:model}

\begin{definition}[Instances]\label{def:instance}
An \emph{instance} with $k\ge1$ options is a list of pairs $(b_i,r_i)$, $i=0,\dots,k-1$, with
\[
  0=b_0<b_1<\dots<b_{k-1},\qquad 1=r_0>r_1>\dots>r_{k-1}\ge0 .
\]
Option $i$ has \emph{price} $b_i$ and \emph{rate} $r_i$; option $0$ is renting.
\end{definition}

An option $i$ with $b_i\ge b_j$ and $r_i\ge r_j$ for some other option $j$ is never needed (of two identical options, keep one), so the monotone ordering loses no generality, and the normalization $r_0=1$ is a choice of the time unit.

Time is continuous.
A demand of rate $1$ starts at time $0$ and stops at a time $T>0$ chosen by an adversary and unknown to the algorithm.
A deterministic online algorithm knows the instance in advance (the \emph{static} setting).
Since the only information it receives is that the demand has not yet stopped, it is a fixed schedule: a purchase time $s_i\in[0,\infty]$ for each option $i\ge1$, where $s_i=\infty$ means that option $i$ is never bought; we put $s_0=0$.
At time $t$ the algorithm runs the best option it owns, with index $\beta(t)\defeq\max\{i:s_i\le t\}$.
Options may be skipped and bought in any order.
The cost is \emph{non-additive}: every purchase is paid in full,
\[
  \ALG(T)\;=\;\sum_{i:\,s_i\le T}b_i\;+\;\int_0^T r_{\beta(t)}\,dt ,
\]
and purchases made at the stopping time $T$ are counted.
The offline optimum knows $T$ and buys a single option at time $0$:
\[
  \OPT(T)\;=\;\min_{0\le i\le k-1}\,(b_i+r_iT).
\]
The \emph{competitive ratio} of an instance $I$ and the worst case over instances with $k$ options are
\[
  \cs(I)\defeq\inf_{\ALG}\ \sup_{T>0}\ \frac{\ALG(T)}{\OPT(T)},\qquad
  v_k\defeq\sup\{\cs(I): I\text{ has }k\text{ options}\}.
\]
The ratio is strict: no additive constant is allowed.
By \cref{lem:reductions} below, $v_k$ is nondecreasing in $k$; in fact it is strictly increasing (\cref{cor:length-n}).
We write $n\defeq k-1$ for the number of options other than renting; general statements are written for instances with $n+1$ options, that is, for $v_{n+1}$.

\begin{remark}[Conventions]\label{rem:conventions}
\begin{enumerate}[label=(\roman*)]
\item \emph{Purchases at the stopping time.}
We count a purchase made at time $T$ in $\ALG(T)$.
If $\ALG(T)$ counted only purchases made before $T$, all our bounds would remain true.
Upper bounds only become easier.
Lower bound proofs stop the demand at a purchase time or at a deadline $T$; one can stop it at $T+\eta$ instead.
Since all rates are at most $1$, $\OPT(T+\eta)\le\OPT(T)+\eta$, and letting $\eta\to0$ gives the same inequalities.
\item \emph{Discrete time.}
Capital investment was introduced in discrete time \cite{ABFFLR99}, while Damaschke adopted the continuous-time model that we use \cite[Sec.~1]{D03}.
For every number of options the worst-case ratio is the same in discrete time, so all our results on $v_k$ hold there as well (\cref{prop:discrete}).
\end{enumerate}
\end{remark}

Three elementary reductions compare instances with different rates and numbers of options.

\begin{lemma}[Reductions]\label{lem:reductions}
\begin{enumerate}[label=(\alph*)]
\item\label{it:red-last-rate} For $k\ge2$, the supremum defining $v_k$ does not change if instances are required to have last rate $r_{k-1}=0$.
\item\label{it:red-monotone} $v_k\le v_{k+1}$ for every $k\ge1$.
\item\label{it:red-essential} For $k\ge2$, the supremum defining $v_k$ does not change if every option is required to be optimal on an interval of positive length, with or without the requirement of~\ref{it:red-last-rate}.
\end{enumerate}
\end{lemma}

\begin{proof}
\ref{it:red-last-rate}: Let $I$ have $k\ge2$ options and last rate $r_*\defeq r_{k-1}>0$.
Let $I'$ have the same prices and the rates $r'_i\defeq(r_i-r_*)/(1-r_*)$, so that $r'_0=1$ and $r'_{k-1}=0$.
A schedule $s$ for $I$ corresponds to the schedule $(1-r_*)s$ for $I'$, and a stopping time $T$ to $(1-r_*)T$; for corresponding schedules and stopping times, the online and offline costs in $I'$ are $\ALG(T)-r_*T$ and $\OPT(T)-r_*T$.
Here $\OPT(T)-r_*T=\min_i(b_i+(r_i-r_*)T)>0$ for $T>0$, and $\ALG(T)\ge\OPT(T)$, so $(\ALG(T)-r_*T)/(\OPT(T)-r_*T)\ge\ALG(T)/\OPT(T)$.
Hence $\cs(I')\ge\cs(I)$, and $I'$ has $k$ options and last rate $0$.

\ref{it:red-monotone}: For $k=1$, $v_1=1\le v_2$.
Let $I$ have $k\ge2$ options, let $0<\delta<1-r_1$, and let $I'$ be $I$ with an additional option of price $b'\in(0,b_1)$ and rate $1-\delta$ inserted after renting.
Given an algorithm for $I'$, run on $I$ the same schedule without the purchase of the new option, renting whenever the new option would be the best one owned.
At every time its rate is at most $1/(1-\delta)$ times the rate of the given algorithm, and its purchases cost no more; and $\OPT_{I'}\le\OPT_I$.
So $\cs(I)\le\cs(I')/(1-\delta)\le v_{k+1}/(1-\delta)$, and $\delta\to0$ gives $\cs(I)\le v_{k+1}$.

\ref{it:red-essential}: Let $I$ have $k\ge2$ options.
Deleting the options that are not optimal on any interval of positive length does not change $\OPT$ and only restricts the algorithm, so the remaining instance $I_0$, with $k_0\le k$ options, satisfies $\cs(I_0)\ge\cs(I)$.
If $k_0=1$, then $\OPT(T)=T$ and $\cs(I)=1$, so let $k_0\ge2$, and let $t_1>0$ be the first breakpoint of $\OPT_{I_0}$.
Insert into $I_0$ an option of price $\delta^2$ and rate $1-\delta$ after renting, as in~\ref{it:red-monotone}.
The difference between the new line $\delta^2+(1-\delta)T$ and $\OPT_{I_0}(T)$ is convex, so the new option is optimal exactly where this difference is nonpositive, which is an interval from $\delta$ to a point that tends to $t_1$ as $\delta\to0$.
So, for small $\delta$, the new option and every old option are optimal on intervals of positive length, and the competitive ratio decreases at most by the factor $1-\delta$, as shown in~\ref{it:red-monotone}.
Repeating this $k-k_0$ times and letting $\delta\to0$ shows that the supremum over instances with $k$ options that are all optimal on intervals of positive length is at least $\cs(I)$.
Finally, the transformation in~\ref{it:red-last-rate} subtracts the same linear function from all lines before rescaling time, so it keeps every option optimal on an interval.
\end{proof}

\paragraph{General transition fees.}
Fujiwara et al.\ \cite{FKF16,FSYY20} study a more general model.
An instance with $k$ options has rates $1=r_0>r_1>\dots>r_{k-1}=0$, the normalization $b_{0,k-1}=1$, and a fee $b_{i,j}$ for switching from option $i$ to option $j>i$, subject to
\begin{equation}\label{eq:fee-constraints}
  b_{l,j}-b_{l,i}\;\le\;b_{i,j}\;\le\;b_{l,j}\qquad(0\le l<i<j\le k-1)
\end{equation}
\cite[Sec.~2.1]{FSYY20}.
The instances of \cite[Sec.~2.1]{FKF16} must in addition satisfy $b_{0,0}\le b_{0,1}\le\dots\le b_{0,k-1}$ and the condition \cite[(4)]{FKF16} that consecutive lines $b_{0,i}+r_it$ cross in increasing order, so that every option is optimal at some time.
Their \emph{investment} instances, where $b_{i,j}=b_{0,j}$ \cite{FKF16}, are thus our instances with last rate $0$, up to scaling, subject to this condition in the case of \cite{FKF16}.

\begin{proposition}\label{prop:general-fees}
For $k\ge2$, the worst-case competitive ratio over instances with $k$ options in the model of \cite{FKF16}, and in that of \cite{FSYY20}, equals $v_k$.
\end{proposition}

\begin{proof}
By \cref{lem:reductions}\ref{it:red-essential}, $v_k$ is the supremum of $\cs(I)$ over our instances $I$ with $k$ options in which the last rate is $0$ and every option is optimal on an interval of positive length.
Scaling all prices and time by the same factor so that $b_{k-1}=1$ does not change $\cs(I)$, and then $I$ satisfies the constraints of \cite[Sec.~2.1]{FSYY20} and of \cite[Sec.~2.1]{FKF16}; in particular consecutive lines cross in increasing order, since every option is optimal on an interval.
So the worst case in each model is at least $v_k$.

Conversely, consider an instance of their model; this direction is \cite[Lemma~7]{FKF16} (see also \cite[Sec.~5]{LPR08}), and we repeat the short argument.
By~\eqref{eq:fee-constraints}, the offline optimum buys a single option at time $0$, so $\OPT(t)=\min_j(b_{0,j}+r_jt)$ \cite[Sec.~2.2]{FSYY20}; moreover every switch costs $b_{i,j}\le b_{0,j}$.
Let $I'$ be our instance with prices $b_{0,j}$ and the same rates, after deleting dominated options and normalizing as in \cref{sec:model}; this changes $\OPT$ at most by a rescaling of time, which does not affect competitive ratios, and buying a dominating option instead of a dominated one is never worse.
Run any algorithm for $I'$ on the original instance, switching at the same times.
It pays the same running costs and at most as much for each switch, and $\OPT$ is the same.
So the competitive ratio of the original instance is at most $\cs(I')\le v_{k'}\le v_k$, where $k'\le k$ is the number of options of $I'$, by \cref{lem:reductions}\ref{it:red-monotone}.
\end{proof}

In particular, every upper bound in this paper holds in their model.
For example, the decisions of \PD{} (\cref{sec:upper}) depend only on $\OPT$, and each of its switches costs at most the price $b_{0,j}$ that the proof of \cref{thm:upper} charges for it.
Our lower bounds use non-additive instances, which belong to their model.
So non-additivity is not an assumption of our results but the source of their hardness (\cref{rem:what-is-needed}).

\subsection{The offline optimum and its levels}\label{sec:levels}

$\OPT$ is concave, nondecreasing and piecewise linear, and $\OPT(T)\le T$ (renting).
We say that option $i$ is \emph{optimal at time $t$} if $\OPT(t)=b_i+r_it$, that is, if it is an optimal offline choice when the demand stops at $t$.
Call an option \emph{essential} if it is optimal on an interval of positive length.
Deleting the other options does not change $\OPT$.
It may restrict the algorithm, but every algorithm we analyze uses essential options only, so an upper bound proved for the reduced instance holds for the original one.

Let $o_0=0<o_1<\dots<o_{k'-1}$ be the essential options, $k'\le k$.
Then $\OPT$ has breakpoints $0=t_0<t_1<\dots<t_{k'-1}$, option $o_j$ is optimal exactly on $[t_j,t_{j+1}]$ (with $t_{k'}\defeq\infty$), and we call
\[
  L_j\defeq\OPT(t_j)\qquad(0\le j\le k'-1)
\]
the \emph{levels} of the instance; $0=L_0<L_1<\dots<L_{k'-1}$.
The set $D(I)\defeq\{L_1,\dots,L_{k'-1}\}$ is the \emph{level set}.
On $[0,t_1]$ we have $\OPT(t)=t$, so $L_1=t_1$.

\begin{fact}\label{fact:price-level}
$b_{o_j}\le L_j$ for every $j$, since $L_j=b_{o_j}+r_{o_j}t_j$.
\end{fact}

$\OPT$ is strictly increasing on $[0,t_{k'-1}]$, and also afterwards if $r_{o_{k'-1}}>0$; if $r_{o_{k'-1}}=0$ it is constant equal to $L_{k'-1}$ after $t_{k'-1}$.
For $0<y\le L_{k'-1}$ (and for every $y>0$ if $r_{o_{k'-1}}>0$) let $\tau(y)\defeq\min\{t:\OPT(t)=y\}$, the time at which $\OPT$ reaches level $y$; thus $\tau(y)=y$ for $y\le L_1$.
Our algorithms are described in terms of levels rather than times, and they use the breakpoints in the following form.
If $\tau(y)$ is defined and $L_j\le y\le L_{j+1}$ (with $L_{k'}\defeq\infty$), then $\tau(y)\in[t_j,t_{j+1}]$, so
\begin{equation}\label{eq:opt-level}
  y=\OPT(\tau(y))=b_{o_j}+r_{o_j}\,\tau(y).
\end{equation}

To bound the ratio of an algorithm it suffices to look at the moments of its purchases.

\begin{lemma}[Checkpoints]\label{lem:checkpoint}
Let $R\ge1$, and consider an algorithm that makes purchases at finitely many times and whose last purchase is the essential option $o_{k'-1}$ of smallest rate.
If $\ALG(s)\le R\cdot\OPT(s)$ at every time $s$ at which it makes a purchase (all purchases made at time $s$ included), then $\ALG(t)\le R\cdot\OPT(t)$ for every $t>0$.
\end{lemma}

\begin{proof}
Let $g\defeq R\cdot\OPT-\ALG$, let $s_1<\dots<s_K$ be the purchase times, and put $s_0\defeq0$; then $s_1>0$, because a purchase at time $0$ would give $\ALG(0)>0=R\cdot\OPT(0)$.
On each interval $[s_{i-1},s_i)$, $\ALG$ is affine and $\OPT$ is concave, so $g$ is concave.
At the left end $g(s_{i-1})\ge0$: for $i=1$ because $g(0)=0$, otherwise by assumption.
As $t\uparrow s_i$, $g(t)$ tends to $R\cdot\OPT(s_i)-\lim_{t\uparrow s_i}\ALG(t)\ge g(s_i)\ge0$, since purchases only increase $\ALG$.
By concavity $g\ge0$ on $[s_{i-1},s_i)$.
After $s_K$, $\ALG$ grows at rate $r_{o_{k'-1}}$, while $\OPT$ grows at rate at least $r_{o_{k'-1}}$; as $R\ge1$, $g$ is nondecreasing there.
\end{proof}

\subsection{Online bidding over a finite universe}\label{sec:bidding}

\begin{definition}[Online bidding \cite{CKNY08}]\label{def:bidding}
Let $U\subset(0,\infty)$ be finite, nonempty, and known to the bidder.
A bidder submits an increasing sequence of positive bids $0<x_1<x_2<\dots<x_M$ with $x_M\ge\max U$.
For a threshold $u\in U$ chosen by the adversary, the bidder pays $\sum_{i\le m}x_i$, where $m$ is the first index with $x_m\ge u$.
The ratio of a sequence is the maximum over $u\in U$ of payment divided by $u$, and $\OB(U)$ is the infimum of the ratio over all sequences.
We put $\OB_n\defeq\sup_{|U|=n}\OB(U)$.
\end{definition}

Round every bid down to the largest element of $U$ not exceeding it, and discard bids below $\min U$ and repeated bids.
For $u\in U$, a rounded bid is at least $u$ exactly when the original bid is, so every threshold is covered by the rounded version of its original covering bid, and no payment increases; hence we may assume that all bids lie in $U$, as in \cite{CKNY08}.
The doubling strategy shows $\OB(U)\le4$ for every $U$ \cite[Thm~1(a)]{CKNY08}, and the lower bound we use is
\begin{equation}\label{eq:ckny}
  \sup_{n\ge1}\OB(\{1,2,\dots,n\})=4
\end{equation}
\cite[Thm~2(a)]{CKNY08}.
 \section{The unbounded case: the ratio tends to 4}\label{sec:unbounded}

\subsection{Scale-separated instances and forcing}\label{sec:forcing}

All our lower bounds use the following instances, whose rates decrease much faster than their prices increase.

\begin{definition}[Scale-separated instances]\label{def:scale-sep}
For a finite set $D=\{d_1<\dots<d_n\}\subset(0,\infty)$ and $\lambda\in(0,1)$, the instance $I(D,\lambda)$ has the $n+1$ options
\[
  (b_0,r_0)=(0,1),\qquad (b_i,r_i)=(d_i,\lambda^i)\quad(1\le i\le n).
\]
For $c>1$ we write $I(c,\lambda,n)\defeq I(\{1,c,c^2,\dots,c^{n-1}\},\lambda)$.
\end{definition}

Fix an algorithm on $I(D,\lambda)$.
Its \emph{records} are the times $\theta_1<\theta_2<\dots<\theta_M$ at which $\beta$ strictly increases.
We write $a_m\defeq\beta(\theta_m)$, so that $1\le a_1<a_2<\dots<a_M\le n$, and $z_m\defeq d_{a_m}$ for the price of the $m$-th record.
The algorithm pays $z_m$ in full at time $\theta_m$; other purchases only add to its cost.

The adversary will stop the demand at the following \emph{deadlines}, which force the algorithm to keep upgrading.

\begin{lemma}[Forcing]\label{lem:forcing}
Let $\gamma>0$ with $\gamma(1+4\lambda)<4$, and suppose that $\ALG(T)\le\gamma\,\OPT(T)$ for all $T>0$ on $I(D,\lambda)$.
Put $T_i\defeq4d_i/\lambda^{i-1}$ for $1\le i\le n$.
Then:
\begin{enumerate}[label=(\alph*)]
\item\label{it:forcing-opt} $\OPT(T_i)\le(1+4\lambda)\,d_i$;
\item\label{it:forcing-beta} $\beta(T_i)\ge i$ for every $i$;
\item\label{it:forcing-records} $0<\theta_1\le T_1$, $\theta_{m+1}\le T_{a_m+1}$ for $1\le m<M$, and $a_M=n$.
\end{enumerate}
\end{lemma}

\begin{proof}
\ref{it:forcing-opt}: Buying option $i$ at time $0$ costs $d_i+\lambda^iT_i=(1+4\lambda)d_i$ up to time $T_i$.

\ref{it:forcing-beta}: If $\beta(T_i)\le i-1$, then $\beta(s)\le i-1$ for all $s\le T_i$, so the algorithm pays rate at least $r_{i-1}=\lambda^{i-1}$ throughout $[0,T_i]$.
Its rent alone is then $\ALG(T_i)\ge\lambda^{i-1}T_i=4d_i>\gamma(1+4\lambda)d_i\ge\gamma\,\OPT(T_i)$ by~\ref{it:forcing-opt}, a contradiction.

\ref{it:forcing-records}: If $\theta_1=0$, then $\ALG(T)\ge b_{a_1}>0$ for every $T>0$ while $\OPT(T)\le T\to0$, which contradicts competitiveness.
By~\ref{it:forcing-beta} with $i=1$, the first record happens by time $T_1$.
For $m<M$ we have $a_m<n$, and~\ref{it:forcing-beta} with $i=a_m+1$ shows that $\beta$ exceeds $a_m$ by time $T_{a_m+1}$; so $\theta_{m+1}\le T_{a_m+1}$.
If $a_M<n$, the same argument with $i=a_M+1$ produces a record after $\theta_M$, which is impossible.
\end{proof}

\begin{remark}[A last rate of zero]\label{rem:last-rate}
\Cref{lem:forcing}, and every lower bound derived from it in \cref{sec:unbounded,sec:bounds,sec:exact}, remain true if the last rate $\lambda^n$ of $I(D,\lambda)$ is replaced by $0$.
The proofs use the rates $r_i=\lambda^i$ only for $i<n$, and the rate of option $n$ only through $\OPT(T_n)\le(1+4\lambda)d_n$, which still holds.
In particular, part~\ref{it:exact-lower} of \cref{thm:exact} holds for these instances.
(That $v_k$ does not change if instances are required to end with a pure buy option, as in \cite{FKF14,FKF16,FSYY20}, is \cref{lem:reductions}\ref{it:red-last-rate}.)
\end{remark}

\subsection{Online bidding embeds into multislope ski rental}\label{sec:embedding}

The forcing lemma turns every algorithm on a scale-separated instance into a bidding strategy for the thresholds $D$, with almost the same ratio.

\begin{proposition}[Embedding]\label{prop:embedding}
For every finite nonempty $D\subset(0,\infty)$ and $\lambda\in(0,1)$,
\[
  \OB(D)\;\le\;(1+4\lambda)\,\cs(I(D,\lambda)).
\]
Consequently $\OB_n\le v_{n+1}$ for every $n\ge1$.
\end{proposition}

\begin{proof}
Let $\gamma>\cs(I(D,\lambda))$ and take an algorithm with $\ALG\le\gamma\,\OPT$ on $I(D,\lambda)$.
If $\gamma(1+4\lambda)\ge4$, the claim $\OB(D)\le\gamma(1+4\lambda)$ follows from $\OB(D)\le4$.
Otherwise \cref{lem:forcing} applies, and we read the record prices $z_1<\dots<z_M$ as a sequence of bids; it ends with $z_M=d_n=\max D$ by \cref{lem:forcing}\ref{it:forcing-records}.
Fix a threshold $d_i\in D$, and let $m$ be the first index with $z_m\ge d_i$, that is, with $a_m\ge i$.
By \cref{lem:forcing}\ref{it:forcing-beta}, $\beta(T_i)\ge i$, so $\theta_m\le T_i$, and by time $T_i$ the algorithm has paid each of $z_1,\dots,z_m$ in full.
With \cref{lem:forcing}\ref{it:forcing-opt},
\[
  z_1+\dots+z_m\;\le\;\ALG(T_i)\;\le\;\gamma\,\OPT(T_i)\;\le\;\gamma(1+4\lambda)\,d_i .
\]
So the bids have ratio at most $\gamma(1+4\lambda)$ for every threshold, and $\OB(D)\le\gamma(1+4\lambda)$.
Letting $\gamma\downarrow\cs(I(D,\lambda))$ proves the inequality.
For $|D|=n$ the instance $I(D,\lambda)$ has $n+1$ options, so $\OB(D)\le(1+4\lambda)v_{n+1}$ for every $\lambda\in(0,1)$, and $\OB_n\le v_{n+1}$.
\end{proof}

\subsection{Proof of \texorpdfstring{\cref{thm:static4}}{Theorem 1.1}}\label{sec:static4-proof}

\thmstaticfour*

\begin{proof}
Let $\eps\in(0,1)$.
By~\eqref{eq:ckny} there is $n$ with $\OB(\{1,\dots,n\})>4-\eps/2$; choose $\lambda\in(0,1)$ with $(4-\eps/2)/(1+4\lambda)>4-\eps$.
By \cref{prop:embedding}, every algorithm has ratio greater than $4-\eps$ on $I(\{1,\dots,n\},\lambda)$, which has $n+1$ options.
By \cref{prop:general-fees}, the same lower bound holds in the general model of \cite{FKF16,FSYY20}.

For the upper bound, \DM{} is $4$-competitive on every instance \cite[Thm~2]{D03}, and so is the earlier doubling algorithm of \cite[Sec.~3.1, Thm~1]{BCN00}. The doubling algorithm of \cref{sec:upper} also has ratio at most $4$ on every instance.
\end{proof}

As $\eps\to0$ the number of options $n+1$ tends to infinity, as it must since $v_k<4$ for each fixed $k$ (\cref{thm:upper}, and already \cite{FSYY20}).
\Cref{thm:lower} below is a quantitative version of this argument: it uses geometric thresholds, for which the bidding constraint can be followed exactly.

\begin{remark}[What the proof uses]\label{rem:what-is-needed}
\begin{enumerate}[label=(\roman*)]
\item \emph{Non-additivity is the source of hardness.}
It is not an assumption of \cref{thm:static4}, which also holds in the general model of \cite{FKF16,FSYY20} (\cref{prop:general-fees}).
But the lower bound needs instances in which every switch is paid in full: the proof of \cref{prop:embedding} uses that by time $T_i$ the algorithm has paid every bid $z_1,\dots,z_m$ in full.
Making switches cheaper never makes an instance harder \cite[Lemma~7]{FKF16}.
At the other extreme, in additive instances ($b_{i,j}=b_j-b_i$) the payments telescope, and the worst case is~$2$ \cite[Thms~6--7]{FKF16}.
\item \emph{Skipping.} The algorithm chooses which option to jump to; its record prices are its bids. If every option had to be bought in turn, the prices $1,2,\dots,n$ alone would make the ratio unbounded as $n\to\infty$.
\item \emph{Dense prices.} The lower bound $(5+\sqrt5)/2$ of \cite{D03} chooses the prices recursively, so that at the target ratio the algorithm must buy every option in turn \cite[Sec.~2]{D03}; skipping is of no use there. The prices $1,2,\dots,n$ are dense on a logarithmic scale and turn every upgrade into a bid in an online bidding game on an almost continuous universe.
\end{enumerate}
\end{remark}

\subsection{Discrete time}\label{sec:discrete}

In the discrete-time model, purchases are made at the start of a day and the demand stops at the end of a day, as in the original model of capital investment \cite[Sec.~2]{ABFFLR99}.
Damaschke observed that \DM{} cannot act at the exact moments it needs in this model, and left open whether its ratio $4$ carries over \cite[Sec.~2]{D03}.
It does, and more generally nothing changes.

\begin{proposition}[Discrete time]\label{prop:discrete}
For every $k$, the worst-case ratio over instances with $k$ options is the same in discrete time as in continuous time.
\end{proposition}

\begin{proof}
For an instance $I$ write $\cs_{\mathrm d}(I)$ for its ratio in discrete time, where costs are compared at integer times $T$; at such times both models have $\OPT(T)=\min_i(b_i+r_iT)$.
For $k=1$ both ratios are $1$, so let $k\ge2$.

First, $\cs_{\mathrm d}(I)\le\cs(I)$.
A continuous-time algorithm is a fixed schedule of purchases, so a discrete-time algorithm can buy, at the start of each day $d$, every option that the continuous one buys during $(d-1,d]$ (during $[0,1]$ for $d=1$).
Up to the end of any day $T$ it pays the same prices, and on day $d$ it runs an option at least as good as the one the continuous algorithm runs at any time in $(d-1,d]$; so at every integer time its cost is at most that of the continuous algorithm.

Conversely, for $B>0$ let $I_B$ be $I$ with all prices multiplied by $B$; scaling time by $B$ shows $\cs(I_B)=\cs(I)$.
Assume $Bb_1\ge1$, and take a discrete-time algorithm for $I_B$ with ratio $\gamma$.
The continuous-time algorithm that makes the purchases of day $j$ at time $j$, instead of at time $j-1$, has paid the same prices at every integer time $d$, and more rent by at most
\[
  \sum_{j=1}^{d}\bigl(r^{(j-1)}-r^{(j)}\bigr)=1-r^{(d)}\le1,
\]
where $r^{(j)}$ is the rate used by the discrete algorithm on day $j$ and $r^{(0)}\defeq1$; indeed on day $j$ it still runs the option of day $j-1$.
Before the first purchase the two costs agree, and afterwards the discrete cost is at least $Bb_1$; so at integer times the continuous cost is at most $(1+1/(Bb_1))\gamma\,\OPT$.
Between two consecutive integers the continuous cost is affine up to its jump at the right end, and $\OPT$ is concave, so the same bound holds at all times $T\ge1$; and on $[0,1)$ the continuous algorithm only rents, which costs $T=\OPT(T)$ since $Bb_1\ge1$.
Hence $\cs(I)=\cs(I_B)\le(1+1/(Bb_1))\,\cs_{\mathrm d}(I_B)$, and letting $B\to\infty$ shows that $\cs(I)$ is at most the discrete worst case for $k$ options.
\end{proof}

So all our results on $v_k$ hold in discrete time; in particular, by the first part of the proof, the day-by-day simulation of \DM{} is $4$-competitive in discrete time.

\subsection{Power-down}\label{sec:powerdown}

In the power-down problem of Augustine, Irani and Swamy \cite{AIS08}, a device has an active state $s_0$ and sleep states $s_1,s_2,\dots$ with power consumption rates $\kappa_0>\kappa_1>\cdots$.
During an idle period of unknown length, the device may move to lower-power states at any times, skipping states if it wishes.
Moving from $s_i$ to $s_j$ costs $d_{i,j}$, and at the end of the idle period the device must return to $s_0$.
The cost is the total energy, and the competitive ratio is defined as for MSSR \cite[Sec.~2]{AIS08}.
Augustine et al.\ normalize every system in two steps \cite[Sec.~3]{AIS08}.
First, the cost of returning to $s_0$ is folded into the transition costs, so that $d_{i,0}=0$.
Second, one may assume $d_{i,j}\le d_{0,j}$, since the device could move from $s_i$ to $s_j$ through $s_0$.
After this normalization $\OPT(t)=\min_j(d_{0,j}+\kappa_jt)$; here each $d_{i,j}$ is taken to be the cheapest cost of moving from $s_i$ to $s_j$, possibly through other states, as is implicit in \cite[Sec.~3]{AIS08}.
So a system is an MSSR instance with prices $b_j=d_{0,j}$, rates $r_j=\kappa_j$ (after scaling time so that $\kappa_0=1$), and switching fees $d_{i,j}\le b_j$.
The special case $d_{i,j}=d_{0,j}$, in which the cost of entering a state does not depend on the state one leaves, is exactly non-additive MSSR \cite[Sec.~2]{AIS08}.
Augustine et al.\ also assume that every state is used by the optimal strategy for some length of the idle period \cite[Sec.~3]{AIS08}.

\begin{corollary}[General power-down]\label{cor:powerdown}
In the power-down problem of \cite{AIS08}, the optimal deterministic competitive ratio over all systems with $k$ states (counting the active state) is $v_k$, and over all systems it is exactly~$4$.
\end{corollary}

\begin{proof}
Non-additive MSSR instances in which every option is optimal on an interval of positive length are power-down systems that satisfy this assumption.
So, by \cref{lem:reductions}\ref{it:red-essential}, the worst case over systems with $k\ge2$ states is at least $v_k$, and by \cref{thm:static4} the worst case over all systems is at least $\sup_kv_k=4$.
Conversely, the second half of the proof of \cref{prop:general-fees} uses only two facts: every switch to option $j$ costs at most $b_j$, and $\OPT(t)=\min_j(b_j+r_jt)$.
Both hold for normalized systems.
So every system with $k$ states has competitive ratio at most $v_k$, and every system has competitive ratio at most $4$, as witnessed by \DM.
\end{proof}

The upper bound in \cref{cor:powerdown} is known.
Lotker, Patt-Shamir and Rawitz observed that, after the normalization of \cite{AIS08}, one may raise every fee $d_{i,j}$ to $d_{0,j}$ without changing the offline optimum, so strategies designed for non-additive instances, such as the $4$-competitive strategies of \cite{BCN00,D03}, work for every power-down system \cite[Sec.~5]{LPR08}.
Fujiwara et al.\ state this explicitly and use it to show that the worst case over systems with $k$ states is approached by non-additive instances \cite[Sec.~1.2 and Lemma~7]{FKF16}, \cite[Sec.~3.1]{FSYY20}.
For general systems, \cite{AIS08} also give a $(3+2\sqrt2)$-competitive strategy and a lower bound of $2.45$, which is subsumed by the bound $(5+\sqrt5)/2$ of \cite{D03}; the interval $[(5+\sqrt5)/2,\,4]$ is still reported in \cite[Sec.~4.2]{FKF16} and \cite[Sec.~1.2]{FSYY20}.
What is new here is the matching lower bound, which is \cref{thm:static4} applied to non-additive instances.

 \section{A fixed number of options}\label{sec:bounds}

\subsection{The upper bound}\label{sec:upper}

Fix an instance with $n+1$ options.
As in \cref{sec:levels}, let $o_0,\dots,o_{n'}$ be its essential options and $0=L_0<L_1<\dots<L_{n'}$ its levels, where $n'=k'-1\le n$.
For $y>0$ let $j(y)\defeq\max\{j: L_j\le y\}$, so that $L_{j(y)}\le y<L_{j(y)+1}$ and, whenever $\tau(y)$ is defined, \eqref{eq:opt-level} applies with $j=j(y)$.

\paragraph{Algorithm \PD$(\psi)$.}
Fix a \emph{phase} $\psi\in[0,\ln2)$ and the target levels $Y_m\defeq e^{\psi}2^m$, $m\in\mathbb Z$.
\emph{Round} $m$ is the time interval $[\tau(Y_{m-1}),\tau(Y_m))$ during which $\OPT$ rises from $Y_{m-1}$ to $Y_m$; it takes place if $Y_{m-1}\le\sup\OPT$, and it never ends if $\OPT$ never reaches $Y_m$.
The algorithm acts only at the start of each round: at the start of round $m$ it buys $o_{j(Y_m)}$, the option for the level at which the round ends, unless it is already owned or $j(Y_m)=0$.
Since $j(Y_m)$ is nondecreasing in $m$, the algorithm runs exactly $o_{j(Y_m)}$ throughout round $m$.

Thus everything about round $m$ carries the index $m$ of the level $Y_m$ at which it ends; only its start is $\tau(Y_{m-1})$.
A purchase in round $m$ has \emph{margin}
\[
  \alpha_m\defeq\ln\frac{Y_m}{L_{j(Y_m)}}\;\ge0 .
\]

\begin{lemma}[A good phase; cf.\ {\cite[Lemma~10 and Cor.~11]{ABDS24}}]\label{lem:phase}
Let $\eta>0$ with $n\eta<\ln2$.
Then there is a phase $\psi$ such that $\alpha_m\ge\eta$ at every purchase of \PD$(\psi)$.
\end{lemma}

\begin{proof}
A purchase in round $m$ with $\alpha_m<\eta$ requires $Y_m\in[L_j,L_je^\eta)$ for $j=j(Y_m)\in\{1,\dots,n'\}$, that is, $\psi+m\ln2\in[\ln L_j,\ln L_j+\eta)$.
So every bad phase lies in the image of $\bigcup_{j=1}^{n'}[\ln L_j,\ln L_j+\eta)$ in $\R/(\ln2)\mathbb Z$, a set of measure at most $n'\eta\le n\eta<\ln2$.
\end{proof}

\begin{lemma}[Cost per round]\label{lem:cost-recursion}
Let $m_0$ be the first round in which \PD$(\psi)$ buys.
For a round $m$ that ends, let $P_m\defeq\lim_{t\uparrow\tau(Y_m)}\ALG(t)$ be the cost at the end of round $m$, before the purchase that starts round $m+1$.
Then:
\begin{enumerate}[label=(\alph*)]
\item\label{it:cost-start} $P_{m_0-1}=Y_{m_0-1}$;
\item\label{it:cost-round} $P_m-P_{m-1}\le Y_m$ for every round $m\ge m_0$ that ends;
\item\label{it:cost-total} $P_m<2Y_m$ for every round $m\ge m_0-1$ that ends.
\end{enumerate}
\end{lemma}

\begin{proof}
\ref{it:cost-start}: At the start of round $m_0-1$ the algorithm owns nothing but renting, and it buys nothing; so $j(Y_{m_0-1})=0$, that is, $Y_{m_0-1}<L_1$.
On $[0,t_1]$ we have $\OPT(t)=t$, so round $m_0-1$ ends at time $\tau(Y_{m_0-1})=Y_{m_0-1}$; up to then the algorithm has paid only rent at rate $1$, so $P_{m_0-1}=Y_{m_0-1}$.

\ref{it:cost-round}: Let $j=j(Y_m)$.
In round $m$ the algorithm pays $b_{o_j}$ if it buys at the start of the round (and nothing otherwise), plus the rent $r_{o_j}(\tau(Y_m)-\tau(Y_{m-1}))\le r_{o_j}\tau(Y_m)$ for running $o_j$.
So $P_m-P_{m-1}\le b_{o_j}+r_{o_j}\tau(Y_m)=Y_m$ by~\eqref{eq:opt-level}.

\ref{it:cost-total}: Adding~\ref{it:cost-start} and~\ref{it:cost-round} for the rounds $m_0,\dots,m$ gives $P_m\le Y_{m_0-1}+Y_{m_0}+\dots+Y_m<2Y_m$.
\end{proof}

\thmupper*

\begin{proof}
Fix an instance with $n+1$ options, $\eta$ with $n\eta<\ln2$, and a phase as in \cref{lem:phase}.
The algorithm buys at most once per round and at most $n'$ times in total, and its last purchase is $o_{n'}$: if $r_{o_{n'}}>0$ every round takes place, and otherwise the first round $m$ with $Y_m\ge L_{n'}$ takes place because $Y_{m-1}<L_{n'}=\sup\OPT$.
By \cref{lem:checkpoint} it therefore suffices to bound the ratio at the start of a round $m$ in which the algorithm buys $o_j$, $j=j(Y_m)$.
By \cref{lem:cost-recursion}\ref{it:cost-total} for round $m-1$, \cref{fact:price-level} and the margin,
\[
\begin{aligned}
  \ALG(\tau(Y_{m-1}))&=P_{m-1}+b_{o_j}<2Y_{m-1}+L_j=2Y_{m-1}+Y_me^{-\alpha_m}\\
  &=(2+2e^{-\alpha_m})\,Y_{m-1}\le(2+2e^{-\eta})\,\OPT(\tau(Y_{m-1})).
\end{aligned}
\]
Hence $\cs(I)\le2+2e^{-\eta}$, and letting $\eta\uparrow\ln2/n$ proves the theorem.
\end{proof}

The same proof with the margin bound $\alpha_m\ge0$ shows that \PD$(\psi)$ has ratio at most $4$ for every phase and every instance.

\begin{remark}\label{rem:upper}
The proof uses only that $\OPT$ has at most $n$ breakpoints, since only these can make a phase bad.
Numerically, the constant $2\ln2$ appears to be asymptotically tight for \PD{} on suitable instances, so a better constant, let alone the order $n^{-2/3}$ of \cref{conj:rate}, would presumably need an algorithm that does not buy on a fixed geometric grid of levels.
\end{remark}

\subsection{The lower bound}\label{sec:lower}

By \cref{prop:embedding}, lower bounds for $v_{n+1}$ follow from lower bounds for online bidding on $n$ thresholds.
We use geometric thresholds $D_c\defeq\{1,c,\dots,c^{n-1}\}$ with $c>1$, for which the bidding constraint becomes a linear recursion.

\begin{lemma}[Geometric thresholds]\label{lem:geometric}
Let $c>1$, and suppose that bids on $D_c$ have ratio at most $r$.
Then they can be taken in $D_c$, and as such, with partial sums $S_j\defeq x_1+\dots+x_j$, they satisfy
\begin{equation}\label{eq:geometric-constraint}
  x_1\le r,\qquad S_{j+1}\le rc\,x_j\quad(1\le j<M),\qquad x_M=c^{n-1}.
\end{equation}
\end{lemma}

\begin{proof}
By \cref{sec:bidding} we may assume that all bids lie in $D_c$; then $x_M\ge\max D_c$ means $x_M=c^{n-1}$.
The threshold $1$ gives $x_1\le r$.
For $j<M$ we have $x_j<c^{n-1}$, so $cx_j\in D_c$, and the first bid that covers $cx_j$ is $x_{j+1}$, since $x_{j+1}>x_j$ lies in $D_c$.
So the threshold $cx_j$ gives $S_{j+1}\le r\,cx_j$.
\end{proof}

\Cref{lem:geometric} with $R=rc$ gives positive numbers with
\begin{equation}\label{eq:bidding-constraint}
  S_{j+1}\le R\,x_j\qquad(1\le j<M).
\end{equation}
Counting how many such numbers there can be, and following their exact growth, is the ``maximal reach'' of doubling strategies for searching on a line with a bounded target distance \cite{HIKL99,LOS01,BDD15}.
We need it only at the ratios
\[
  R_N\defeq4\cos^2(\pi/N)\qquad(N\ge3),
\]
so $R_3=1$, $R_4=2$, $R_6=3$, and $R_N\uparrow4$.

\begin{lemma}[Maximal reach {\cite{HIKL99,LOS01}, \cite[Thm~1 and Prop.~2]{BDD15}}]\label{lem:reach}
Let $N\ge3$ and $R=R_N$.
If positive numbers $x_1,\dots,x_M$ satisfy~\eqref{eq:bidding-constraint}, then $M\le N-2$ and $x_M\le R^{(N-4)/2}x_1$.
\end{lemma}

\begin{proof}
Let $\varphi\defeq\pi/N$, so that $\sqrt R=2\cos\varphi$, and put
\[
  u_j\defeq R^{(j-1)/2}\,\frac{\sin(j\varphi)}{\sin\varphi}\qquad(0\le j\le N-1).
\]
Then $u_0=0$, $u_1=1$, and $u_j>0$ for $1\le j\le N-1$, since $0<j\varphi<\pi$.
The identity $\sin((j+1)\varphi)+\sin((j-1)\varphi)=2\cos\varphi\sin(j\varphi)$ gives
\begin{equation}\label{eq:reach-recursion}
  u_{j+1}=R\,(u_j-u_{j-1})\qquad(1\le j\le N-2),
\end{equation}
and the same trigonometric identity with $j+1$ in place of $j$ gives $u_{j+1}-u_j=R^{(j-1)/2}\sin((j+2)\varphi)/\sin\varphi\ge0$ for $0\le j\le N-2$.
So $u$ is nondecreasing on $\{0,\dots,N-1\}$, with $u_{N-1}=u_{N-2}=R^{(N-2)/2}$.

Put $S_0\defeq0$ and add the auxiliary number $S_{M+1}\defeq Rx_M$, so that $S_{j+1}\le R(S_j-S_{j-1})$ for $1\le j\le M$.
Let $f(s)\defeq R(1-1/s)$, which is increasing for $s>0$; then~\eqref{eq:reach-recursion} reads $u_{j+1}/u_j=f(u_j/u_{j-1})$ for $2\le j\le N-2$.
We claim that
\[
  \frac{S_j}{S_{j-1}}\le\frac{u_j}{u_{j-1}}\qquad\text{for }2\le j\le\min\{M+1,N-1\}.
\]
For $j=2$ both sides compare as $S_2/S_1\le R=u_2/u_1$.
If the claim holds for some $j<\min\{M+1,N-1\}$, then
\[
  \frac{S_{j+1}}{S_j}\le R\Bigl(1-\frac{S_{j-1}}{S_j}\Bigr)=f\Bigl(\frac{S_j}{S_{j-1}}\Bigr)\le f\Bigl(\frac{u_j}{u_{j-1}}\Bigr)=\frac{u_{j+1}}{u_j}.
\]
If $M\ge N-1$, the claim for $j=N-1$ gives $S_{N-1}/S_{N-2}\le u_{N-1}/u_{N-2}=1$, which is impossible for the partial sums of positive numbers; so $M\le N-2$.
Multiplying the claim for $2\le j\le M+1$ gives
\[
  Rx_M=S_{M+1}\le S_1\,u_{M+1}\le x_1u_{N-1}=x_1R^{(N-2)/2},
\]
since $u$ is nondecreasing and $M+1\le N-1$.
\end{proof}

\thmlower*

\begin{proof}
Fix $N\ge3$ and $R=R_N$; for $N=3$ the claim $v_{n+1}\ge1$ is trivial, so let $N\ge4$.
Let $c>1$ with $c^n>R^{(N-2)/2}$, and suppose that bids on $D_c$ had ratio $r<R/c$.
By \cref{lem:geometric}, and since $rc<R$, they would satisfy~\eqref{eq:bidding-constraint}, and \cref{lem:reach} would give
\[
  c^{n-1}=x_M\le R^{(N-4)/2}x_1\le R^{(N-4)/2}\cdot\frac Rc ,
\]
that is, $c^n\le R^{(N-2)/2}$, a contradiction.
So $\OB(D_c)\ge R/c$, and by \cref{prop:embedding}, $v_{n+1}\ge R/(c(1+4\lambda))$ for every $\lambda\in(0,1)$.
Letting $\lambda\to0$ and $c\downarrow R^{(N-2)/(2n)}$ gives $v_{n+1}\ge R^{1-(N-2)/(2n)}$.

For the explicit bound let $N^*\defeq(2\pi^2n/\ln2)^{1/3}$ and $N\defeq\ceil{N^*}$; then $N\ge4$ and $N-2<N^*\le N$.
With $s\defeq(N-2)/(2n)$, the bounds $\sin^2u\le u^2$, $R_N\le4$ and $1-e^{-u}\le u$ give
\[
  1-\tfrac14R_N^{\,1-s}=\Bigl(1-\frac{R_N}4\Bigr)+\frac{R_N}4\bigl(1-R_N^{-s}\bigr)\le\sin^2\frac\pi N+s\ln R_N\le\frac{\pi^2}{N^2}+\frac{(N-2)\ln2}n .
\]
Since $\pi^2/N^2\le\pi^2/N^{*2}$ and $(N-2)\ln2/n<N^*\ln2/n=2\pi^2/N^{*2}$,
\[
  4-R_N^{\,1-s}\;<\;\frac{12\pi^2}{N^{*2}}\;=\;12\Bigl(\frac{\pi\ln2}{2n}\Bigr)^{2/3},
\]
and $12(\pi\ln2/2)^{2/3}=12.7002\ldots$.
\end{proof}

The same argument gives $\OB_n\ge\OB(D_c)\ge R_N/c$ for online bidding itself, for every $N\ge3$ and every $c>1$ with $c^n>R_N^{(N-2)/2}$.
Letting $c\downarrow R_N^{(N-2)/(2n)}$ gives $\OB_n\ge R_N^{1-(N-2)/(2n)}$ for every $N\ge3$, and the choice $N=\ceil{N^*}$ made above gives $\OB_n\ge4-12(\pi\ln2/(2n))^{2/3}$.

\begin{remark}\label{rem:exponent}
The exponent $2/3$ comes from counting the bids exactly: \cref{lem:reach} allows $N-2\approx\pi/\sqrt\delta$ bids at ratio $4(1-\delta)$, while a count of order $1/\delta$ would only give a gap of order $n^{-1/2}$.
With the exact count $M\le N-2$ but the crude growth $x_M\le R^{M-1}x_1$, the same proof gives $v_{n+1}\ge R_N^{1-(N-2)/n}$, that is, the constant $12(\pi\ln2)^{2/3}=20.16\ldots$ instead of $12.70\ldots$.
\end{remark}

\corgap*

\begin{proof}
The left inequality is \cref{thm:upper} and the right one is \cref{thm:lower}.
\end{proof}
 \section{Exact characterization: \texorpdfstring{$v_{n+1}=W_n$}{v(n+1) = W(n)}}\label{sec:exact}

\subsection{The level-bidding game}\label{sec:wgame}

\begin{definition}[Level-bidding game]\label{def:wgame}
Let $D=\{d_1<\dots<d_n\}\subset(0,\infty)$, and write $\sigma(d_i)\defeq d_{i+1}$ for the successor in $D$, with $\sigma(d_n)\defeq\infty$.
A \emph{strategy} for $D$ consists of
\begin{itemize}
\item an initial level $y_0\in(0,d_1]$,
\item purchase points $z_1<z_2<\dots<z_M$ in $D$ with $z_M=d_n$, and
\item levels $y_m\in[z_m,\sigma(z_m)]$ for $1\le m\le M-1$.
\end{itemize}
With $A_m\defeq y_0+y_1+\dots+y_{m-1}$, the \emph{ratio} of the strategy is
\[
  \ratio\defeq\max_{1\le m\le M}\ \frac{A_m+z_m}{y_{m-1}} .
\]
We let $W(D)$ be the infimum of the ratio over all strategies for $D$, and $W_n\defeq\sup_{|D|=n}W(D)$.
For $D=\emptyset$ (an instance in which only renting is essential) we put $W(\emptyset)\defeq1$.
\end{definition}

A strategy describes an algorithm in terms of the levels of $\OPT$: when $\OPT$ reaches $y_{m-1}$, buy the essential option whose level is $z_m$, and keep it until $\OPT$ reaches $y_m$.
The $m$-th term of the ratio bounds $\ALG/\OPT$ just after the $m$-th purchase: $A_m$ bounds the cost so far and $z_m$ bounds the price of the new option (\cref{fact:price-level}).
Compared with online bidding on a continuum of thresholds, where the bids are $y_0,y_1,\dots$ and the $m$-th term would be $(A_m+y_m)/y_{m-1}$, the payment in the successful round drops from $y_m$ to $z_m\le y_m$.

\begin{example}\label{ex:small-W}
$W(\{d\})=2$: the only purchase sequence is $z_1=d$, with ratio $(y_0+d)/y_0\ge2$.
For $D=\{1,a\}$ with $a>1$ there are two purchase sequences.
Buying $a$ directly gives ratio at least $1+a$ (take $y_0=1$).
Buying $1$ and then $a$ gives terms $1+1/y_0$ and $(y_0+y_1+a)/y_1\ge2+y_0/a$ (take $y_1=a$); equalizing them gives $(3+\sqrt{1+4/a})/2$.
So $W(\{1,a\})=\min\{1+a,\,(3+\sqrt{1+4/a})/2\}$, which is maximized where $a^3-a^2-1=0$; this gives $W_2=2.4655\ldots=v_3$, in accordance with \cref{thm:exact,cor:exact}.
\end{example}

\begin{lemma}[Basic properties]\label{lem:W-basic}
\begin{enumerate}[label=(\alph*)]
\item\label{it:W-four} $W(D)<4$ for every finite $D$.
\item\label{it:W-mono} If $X\ge4\max D$, then $W(D)\le W(D\cup\{X\})$. Consequently $W(D)\le W_n$ whenever $|D|\le n$, and $W_n$ is nondecreasing in $n$.
\end{enumerate}
\end{lemma}

\begin{proof}
\ref{it:W-four}:
For $x\ge d_1$ write $\floor{x}_D\defeq\max\{d\in D:d\le x\}$.
Fix $Y_0\in(0,d_1)$ and put $Y_j\defeq2^jY_0$ for $j\ge1$.
Let $J_1<J_2<\dots<J_M$ be the indices $j\ge1$ with $Y_j\ge d_1$ at which $\floor{Y_j}_D$ differs from $\floor{Y_{j-1}}_D$ (or the latter is undefined), stopping at the first $J_M$ with $\floor{Y_{J_M}}_D=d_n$.
Put $z_m\defeq\floor{Y_{J_m}}_D$ and $y_{m-1}\defeq Y_{J_m-1}$.
This is a legal strategy: $0<y_0<d_1$, and for $m<M$ the level $y_m=Y_{J_{m+1}-1}$ has $\floor{y_m}_D=z_m$, so $y_m\in[z_m,\sigma(z_m))$.
The levels $y_0,\dots,y_{m-1}$ are distinct terms $Y_j$ with $j\le J_m-1$, so $A_m<2Y_{J_m-1}$, and $z_m\le Y_{J_m}=2Y_{J_m-1}$.
Hence every term is $(A_m+z_m)/y_{m-1}<4$, and so is their maximum.

\ref{it:W-mono}:
Let $D'\defeq D\cup\{X\}$ and $W(D')<R<4$, which is possible by~\ref{it:W-four}, and take a strategy for $D'$ with ratio at most $R$.
Its last purchase is $X$.
If the purchase before it were not $d_n$, the level before buying $X$ would be at most $d_n$ (it is at most the successor in $D'$ of a point below $d_n$, or at most $d_1$ if $X$ is the first purchase), and the last term would be at least $X/d_n\ge4>R$.
So the strategy buys $d_n$ and then $X$.
Deleting the last purchase, together with the level before it, leaves a strategy for $D$ whose terms are the first terms of the original one; so $W(D)\le R$.
For the consequences, add points of this kind one at a time.
\end{proof}

\subsection{The theorem}\label{sec:thmB}

\begin{theorem}[Exact characterization]\label{thm:exact}
\begin{enumerate}[label=(\alph*)]
\item\label{it:exact-upper} For every instance $I$, $\cs(I)\le W(D(I))$.
\item\label{it:exact-lower} For every finite $D\subset(0,\infty)$ and $\lambda\in(0,1)$, $\cs(I(D,\lambda))\ge W(D)/(1+4\lambda)$.
\item\label{it:exact-equal} Consequently $v_{n+1}=W_n$ for every $n\ge1$; the supremum defining $v_{n+1}$ is approached by scale-separated instances $I(D,\lambda)$ with $|D|=n$ and $\lambda\to0$; and $v_k$ is nondecreasing in $k$.
\end{enumerate}
\end{theorem}

\begin{proof}[Proof of~\ref{it:exact-upper}]
If only renting is essential, the ratio is $1$.
Otherwise let $o_0,\dots,o_{n'}$ be the essential options, $D=D(I)=\{L_1<\dots<L_{n'}\}$, and for a level $z=L_j$ write $o(z)\defeq o_j$; by \cref{fact:price-level}, $b_{o(z)}\le z$.
Take a strategy $(y_0,z_1,y_1,\dots,z_M)$ for $D$ with ratio at most $R$, and run the following algorithm: rent, and for $m=1,\dots,M$ buy $o(z_m)$ at time $s_{m-1}\defeq\tau(y_{m-1})$.
All these times are defined, since $y_{m-1}\le z_M=L_{n'}$.

\emph{Timing.}
We have $y_0\le d_1\le z_1\le y_1\le\sigma(z_1)\le z_2\le y_2\le\cdots$, so $s_0\le s_1\le\dots\le s_{M-1}$ and the purchases are made in the order of $m$.
Moreover $s_0=\tau(y_0)=y_0$, since $y_0\le L_1$.

\emph{Bookkeeping.}
Several purchases may happen at the same time, so we count them in the order of $m$.
Let $G_m$ be the rent paid up to time $s_m$ plus the prices of the first $m$ purchases.
Then $G_0=s_0=y_0=A_1$.
For $1\le m\le M-1$ the purchases with index at most $m$ are made by time $s_{m-1}$ and those with larger index at time $s_m$ or later, so the algorithm runs $o\defeq o(z_m)$ during $[s_{m-1},s_m)$ and
\[
  G_m=G_{m-1}+b_o+r_o(s_m-s_{m-1})\le G_{m-1}+b_o+r_os_m=G_{m-1}+\OPT(s_m)=G_{m-1}+y_m ;
\]
here $b_o+r_os_m=\OPT(s_m)$ by~\eqref{eq:opt-level}, since $s_m=\tau(y_m)$ and $y_m\in[z_m,\sigma(z_m)]$ lies between the level $z_m$ of $o$ and the next level.
By induction, $G_m\le A_{m+1}$ for $0\le m\le M-1$.

\emph{Checkpoints.}
Let $s$ be a purchase time, and let $m$ be the largest index with $s_{m-1}=s$.
At time $s$ exactly the purchases with index at most $m$ have been made, so
\[
  \ALG(s)=G_{m-1}+b_{o(z_m)}\le A_m+z_m\le R\,y_{m-1}=R\,\OPT(s).
\]
The last purchase is $o(z_M)=o_{n'}$, and $R\ge1$ because the first term $(y_0+z_1)/y_0$ exceeds $1$.
By \cref{lem:checkpoint} the algorithm has ratio at most $R$; taking the infimum over strategies gives $\cs(I)\le W(D(I))$.
\end{proof}

\begin{proof}[Proof of~\ref{it:exact-lower}]
If $D=\emptyset$ there is nothing to prove, since $W(\emptyset)=1$; so let $D$ be nonempty.
Let $\eps\defeq4\lambda$ and suppose, for a contradiction, that some algorithm satisfies $\ALG\le\gamma\,\OPT$ on $I(D,\lambda)$ with $\gamma(1+\eps)<W(D)$.
By \cref{lem:W-basic}\ref{it:W-four}, $\gamma(1+\eps)<4$, so \cref{lem:forcing} applies: its records satisfy $0<\theta_1\le T_1$, $\theta_{m+1}\le T_{a_m+1}$ and $a_M=n$, where $T_i=4d_i/\lambda^{i-1}$.
Recall $z_m=d_{a_m}$, and put $u_i\defeq\OPT(\theta_{i+1})$ for $0\le i\le M-1$.

\emph{Bills.}
Let $B_0\defeq\theta_1$ be the rent paid before the first record, and for $1\le i\le M-1$ let
\[
  B_i\defeq z_i+\lambda^{a_i}(\theta_{i+1}-\theta_i)
\]
be the price of the $i$-th record plus the rent for running option $a_i$ until the next record.
The algorithm runs option $0$ on $[0,\theta_1)$ and option $a_i$ on $[\theta_i,\theta_{i+1})$, and any purchases other than the records only add to its cost.
So up to time $\theta_m$ it pays at least $B_0,\dots,B_{m-1}$ and the price $z_m$, and
\begin{equation}\label{eq:bills}
  B_0+\dots+B_{m-1}+z_m\;\le\;\ALG(\theta_m)\;\le\;\gamma\,u_{m-1}\qquad(1\le m\le M).
\end{equation}

\emph{Each bill pays for a level.}
Since $\OPT$ is nondecreasing, \cref{lem:forcing} gives $u_0\le\OPT(T_1)\le(1+\eps)d_1$ and $u_i\le\OPT(T_{a_i+1})\le(1+\eps)\sigma(z_i)$ for $1\le i\le M-1$.
On the other hand, $u_0=\OPT(\theta_1)\le\theta_1=B_0$, and for $1\le i\le M-1$, buying option $a_i$ at time $0$ gives
\[
  u_i\le z_i+\lambda^{a_i}\theta_{i+1}=B_i+\lambda^{a_i}\theta_i\le(1+\eps)B_i ,
\]
because $\theta_i\le T_{a_{i-1}+1}$ (with $a_0\defeq0$) and $a_i\ge a_{i-1}+1$ give $\lambda^{a_i}\theta_i\le4\lambda^{a_i-a_{i-1}}d_{a_{i-1}+1}\le4\lambda\,d_{a_i}=\eps z_i\le\eps B_i$.

\emph{The strategy.}
Put $\hat y_0\defeq\min\{B_0,d_1\}$ and $\hat y_i\defeq\min\{B_i,\sigma(z_i)\}$ for $1\le i\le M-1$.
Since $B_0=\theta_1>0$ and $B_i\ge z_i$, these are legal levels, so $(\hat y_0,z_1,\hat y_1,\dots,z_M)$ is a strategy for $D$.
Each $\hat y_i$ is at most $B_i$, and by the two bounds on $u_i$, $u_i\le(1+\eps)\hat y_i$.
So by~\eqref{eq:bills}, for every $m$,
\[
  \hat A_m+z_m\;\le\;B_0+\dots+B_{m-1}+z_m\;\le\;\gamma\,u_{m-1}\;\le\;\gamma(1+\eps)\,\hat y_{m-1},
\]
and the strategy has ratio at most $\gamma(1+\eps)<W(D)$, contradicting the definition of $W(D)$.
\end{proof}

\begin{proof}[Proof of~\ref{it:exact-equal}]
An instance with $n+1$ options has at most $n$ levels, so by~\ref{it:exact-upper} and \cref{lem:W-basic}\ref{it:W-mono}, $\cs(I)\le W(D(I))\le W_n$.
Conversely, for $|D|=n$ the instance $I(D,\lambda)$ has $n+1$ options, and~\ref{it:exact-lower} gives $v_{n+1}\ge W(D)/(1+4\lambda)$ for every $\lambda\in(0,1)$.
Hence $v_{n+1}=W_n$, and monotonicity of $v_k$ follows from that of $W_n$.
\end{proof}

\begin{remark}\label{rem:W-remarks}
\begin{enumerate}[label=(\roman*)]
\item \PD{} of \cref{sec:upper} is a strategy for the level-bidding game (the doubling strategy of \cref{lem:W-basic}\ref{it:W-four} with a chosen phase), so \cref{thm:upper} can also be read as $W_n\le2+2\cdot2^{-1/n}$.
\item For $k=3,4$, the extremal instances of \cite[Thms~2--3]{FKF16} are limits in which all intermediate rates tend to $0$ (with $r_1>r_2$ for $k=4$), in line with part~\ref{it:exact-equal}.
\item By \cref{rem:last-rate}, part~\ref{it:exact-lower} also holds for the instance $I(D,\lambda)$ with its last rate replaced by $0$; so all values above are the same if instances must end with a pure buy option.
\end{enumerate}
\end{remark}

\subsection{A dynamic program}\label{sec:dp}

$W(D)$ is decided by a simple dynamic program over the points of $D$.
We use a virtual point $d_0\defeq0$ with successor $d_1$.

\begin{lemma}[Dynamic program]\label{lem:dp}
Let $D=\{d_1<\dots<d_n\}$ and $\mu>0$.
Consider the states $0,1,\dots,n$, start in state $0$ with history $A=0$, and allow a move from state $i$ with history $A$ to a state $j>i$ if and only if
\begin{equation}\label{eq:dp-feasible}
  A+d_j\le\mu\,d_{i+1},
\end{equation}
leading to history $A+\max\{d_i,(A+d_j)/\mu\}$.
Then $D$ has a strategy with ratio at most $1+\mu$ if and only if state $n$ can be reached.
Condition~\eqref{eq:dp-feasible} and the new history are monotone in $A$, so it suffices to keep the least history at each state, and reachability is decided in $O(n^2)$ arithmetic operations.
\end{lemma}

\begin{proof}
Since $A_m=A_{m-1}+y_{m-1}$ (with $A_0\defeq0$), the $m$-th term is at most $1+\mu$ if and only if
\[
  A_{m-1}+z_m\le\mu\,y_{m-1}.
\]
Write $z_m=d_{j_m}$ and $j_0\defeq0$; the constraint on the level is $y_{m-1}\in[d_{j_{m-1}},d_{j_{m-1}+1}]$ (for $m=1$, $y_0\in(0,d_1]$).
Given a strategy with ratio at most $1+\mu$, follow the moves $j_0\to j_1\to\dots\to j_M=n$ and let $Q_m$ be the history after $m$ moves.
By induction $Q_{m-1}\le A_{m-1}$: the move to $j_m$ is allowed because $Q_{m-1}+d_{j_m}\le A_{m-1}+z_m\le\mu y_{m-1}\le\mu d_{j_{m-1}+1}$, and $Q_m\le A_{m-1}+y_{m-1}=A_m$ because $y_{m-1}\ge d_{j_{m-1}}$ and $y_{m-1}\ge(A_{m-1}+z_m)/\mu$.
Conversely, given allowed moves $0=j_0\to\dots\to j_M=n$ with histories $Q_m$, put $z_m\defeq d_{j_m}$ and $y_{m-1}\defeq\max\{d_{j_{m-1}},(Q_{m-1}+d_{j_m})/\mu\}$.
Then $A_m=Q_m$, the level constraints hold by~\eqref{eq:dp-feasible}, $y_0=d_{j_1}/\mu>0$, and every term is at most $1+\mu$.

For the last claim, if a move is allowed from $(i,A)$, it is allowed from $(i,A')$ for every $A'\le A$ and leads to a history that is not larger.
\end{proof}
 \section{The spectral formula and exact values}\label{sec:spectral}

The dynamic program of \cref{lem:dp} fails exactly when a certain system of linear inequalities holds along a ``predecessor table''.
Taking these inequalities with equality turns each table into an eigenvalue problem for a nonnegative integer matrix.

\subsection{Predecessor tables and a failure criterion}\label{sec:tables}

\begin{definition}[Tables]\label{def:table}
For $m\ge1$, a \emph{table of length $m$} is a nondecreasing sequence of integers $p(1),\dots,p(m-1)$ with $0\le p(j)<j$.
We set $p(0)\defeq0$ and the sentinel $p(m)\defeq m$, and define
\[
  q(i)\defeq\min\{j\in\{1,\dots,m\}: p(j)>i\}\qquad(0\le i\le m-1).
\]
We write $\Tab_m$ for the set of tables of length $m$, and call $p(j)=j-1$ the \emph{lag-1 table}.
\end{definition}

Tables of length $m$ correspond to Dyck paths of semilength $m-1$, so $|\Tab_m|$ is the Catalan number $\frac1m\binom{2m-2}{m-1}$; the first values are $1,1,2,5,14,42$.
In the dynamic program, $p(j)$ will be the earliest state from which $j$ can be reached, and $q(i)$ the first state whose earliest predecessor exceeds $i$; in particular $i$ is not a feasible predecessor of $q(i)$.
We use the following elementary facts: $q$ is nondecreasing; $p(l)\le i$ for $l<q(i)$; and $q(i)\ge i+2$ for $i\le m-2$, while $q(m-1)=m$.

Fix $D=\{d_1<\dots<d_n\}$ and $\mu>0$, and run the dynamic program of \cref{lem:dp}.
Call a state \emph{reachable} if it can be reached, and let $H_i$ be the least history with which a reachable state $i$ can be reached.
A reachable $i<j$ is a \emph{feasible predecessor} of $j$ if the move from $(i,H_i)$ to $j$ is allowed.
By monotonicity in the history (\cref{lem:dp}), a reachable $j\ge1$ has a feasible predecessor, and $H_j$ is the least history obtained by a move from $(i,H_i)$ over its feasible predecessors~$i$.

\begin{lemma}[Earliest predecessors]\label{lem:earliest}
\begin{enumerate}[label=(\roman*)]
\item\label{it:ep-prefix} The reachable states are $0,1,\dots,m-1$ for some $m\le n+1$ ($m=n+1$ if all states are reachable).
\item\label{it:ep-mono} For reachable $j\ge1$ let $p(j)$ be its least feasible predecessor. Then $p$ is nondecreasing.
\item\label{it:ep-hist} $H$ is nondecreasing on the reachable states, and $H_j$ is attained by the move from $p(j)$.
\item\label{it:ep-floor} $H_j=H_{p(j)}+(H_{p(j)}+d_j)/\mu$.
\end{enumerate}
\end{lemma}

\begin{proof}
If a reachable $i$ is not a feasible predecessor of $j$, that is $H_i+d_j>\mu d_{i+1}$, then it is not one of any $j'>j$ either, since $d_{j'}>d_j$.

\ref{it:ep-prefix}: Let $m$ be the least unreachable state.
Every reachable $i<m$ fails to be a feasible predecessor of $m$, hence of every $j>m$.
By induction on $j>m$, the state $j$ is unreachable, because every state below it is either unreachable or a reachable $i<m$.

\ref{it:ep-mono}: Every reachable $i<p(j)$ is not a feasible predecessor of $j$, hence not of any $j'>j$; so $p(j')\ge p(j)$.

\ref{it:ep-hist}: A move from $(i,H_i)$ to $j$ leads to the history $F_j(H_i,d_i)$, where $F_j(H,d)\defeq H+\max\{d,(H+d_j)/\mu\}$ is nondecreasing in $H$, in $d$, and in $d_j$.
We argue by induction on $j\ge1$, assuming that $H$ is nondecreasing on $\{0,\dots,j-1\}$ (for $j=1$ there is nothing to assume).
Every feasible predecessor $i$ of $j$ satisfies $i\ge p(j)$, so $H_i\ge H_{p(j)}$ and $d_i\ge d_{p(j)}$, and the least history is $H_j=F_j(H_{p(j)},d_{p(j)})$.
For $j=1$ this gives $H_1\ge0=H_0$; for $j\ge2$, $H_j=F_j(H_{p(j)},d_{p(j)})\ge F_{j-1}(H_{p(j-1)},d_{p(j-1)})=H_{j-1}$, because $p(j)\ge p(j-1)$ and $d_j>d_{j-1}$.

\ref{it:ep-floor}: Let $i=p(j)$.
If $i=0$, then $d_0=0$ and the claim is the definition.
If $i\ge1$, then $i-1$ is reachable and is not a feasible predecessor of $j$: $H_{i-1}+d_j>\mu d_i$.
As $H_i\ge H_{i-1}$, this gives $(H_i+d_j)/\mu>d_i$, so the maximum in $F_j$ is attained by the second term.
\end{proof}

\begin{proposition}[Failure criterion]\label{prop:failure}
Let $D=\{d_1<\dots<d_n\}$ and $\mu>0$.
Then $D$ has no strategy with ratio at most $1+\mu$ if and only if there are $m\le n$ and $p\in\Tab_m$ such that the numbers $A_0\defeq0$ and $A_j\defeq A_{p(j)}+(A_{p(j)}+d_j)/\mu$, $1\le j\le m-1$, satisfy
\begin{equation}\label{eq:failure}
  A_i+d_{q(i)}>\mu\,d_{i+1}\qquad\text{for all }0\le i\le m-1.
\end{equation}
\end{proposition}

\begin{proof}
By \cref{lem:dp}, ``no strategy'' means that state $n$ is unreachable.

\emph{Necessity.}
Let $m\le n$ be the least unreachable state, and let $p$ be the earliest-predecessor table of \cref{lem:earliest} on $\{1,\dots,m-1\}$, with $p(m)=m$.
It is a table of length $m$ by \cref{lem:earliest}\ref{it:ep-mono}, and by \cref{lem:earliest}\ref{it:ep-hist}--\ref{it:ep-floor} the least histories satisfy the recursion of the table, $H_j=A_j$.
Let $0\le i\le m-1$.
If $q(i)<m$, then $p(q(i))>i$, so $i$ is not a feasible predecessor of $q(i)$; if $q(i)=m$, then $i$ is not a feasible predecessor of the unreachable state $m$.
In both cases $A_i+d_{q(i)}>\mu d_{i+1}$.

\emph{Sufficiency.}
The numbers $A_j$ are nondecreasing in $j$, by induction, because $p$ is nondecreasing and $d$ is increasing.
We claim that along every sequence of allowed moves from state $0$, every visited state $j$ satisfies $j<m$ and has history at least $A_j$.
This holds at the start.
Consider a move from a visited state $i<m$, with history $H\ge A_i$, to some $j>i$.
If $j\ge q(i)$, then $H+d_j\ge A_i+d_{q(i)}>\mu d_{i+1}$ by~\eqref{eq:failure}, so the move is not allowed; this includes every $j\ge m$, since $q(i)\le m$.
Otherwise $j<q(i)\le m$, so $p(j)\le i$ and $H\ge A_i\ge A_{p(j)}$, and the new history is at least $H+(H+d_j)/\mu\ge A_{p(j)}+(A_{p(j)}+d_j)/\mu=A_j$.
So state $n\ge m$ is never reached.
\end{proof}

The table in the sufficiency part need not be the earliest-predecessor table of $D$; any table satisfying~\eqref{eq:failure} certifies failure.

\subsection{Table matrices}\label{sec:table-matrices}

To turn~\eqref{eq:failure} into a matrix inequality, introduce a variable $h_j$ for the level chosen at the move from $p(j)$ to $j$, so that $A_j=A_{p(j)}+h_j$ and $\mu h_j=A_{p(j)}+d_j$.

\begin{definition}[Table matrices]\label{def:matrices}
Let $p\in\Tab_m$.
The matrix $\Cp$ acts on vectors $(d,h)$ with $d=(d_1,\dots,d_m)$ and $h=(h_1,\dots,h_{m-1})$.
Define linear forms $A_0\defeq0$ and $A_j\defeq A_{p(j)}+h_j$ for $1\le j\le m-1$.
The $d$-row $i+1$ of $\Cp(d,h)$ is $A_i+d_{q(i)}$ for $0\le i\le m-1$, and the $h$-row $j$ is $A_{p(j)}+d_j$ for $1\le j\le m-1$.
\end{definition}

So $\Cp$ is a square nonnegative integer matrix of size $2m-1$, and~\eqref{eq:failure} says that $\Cp(d,h)\ge\mu\,(d,h)$, with equality in the $h$-rows and strict inequality in the $d$-rows.
We write $\rho(X)$ for the spectral radius of a matrix $X$.

\begin{example}\label{ex:m2}
For $m=1$, $\Cp=(1)$.
For $m=2$ the only table is $p(1)=0$, with $q(0)=q(1)=2$ and $A_1=h_1$, so on $(d_1,d_2,h_1)$
\[
  \Cp=\begin{pmatrix}0&1&0\\0&1&1\\1&0&0\end{pmatrix},\qquad \det(xI-\Cp)=x^3-x^2-1,
\]
and $1+\rho(\Cp)=2.4655\ldots=v_3$.
\end{example}

\begin{lemma}[Perron vectors]\label{lem:perron}
Let $p\in\Tab_m$.
Then $\Cp$ is irreducible, and it has a positive eigenvector for $\Lambda\defeq\rho(\Cp)$ whose $d$-part is strictly increasing, $d_1<d_2<\dots<d_m$.
\end{lemma}

\begin{proof}
For $m=1$ there is nothing to prove, so let $m\ge2$.

\emph{Irreducibility.}
Draw an arc from coordinate $u$ to coordinate $w$ when row $u$ of $\Cp$ has a positive entry in column $w$.
For $1\le j\le m-1$, the $d$-row $j$ contains $d_{q(j-1)}$ with $q(j-1)>j$; following such arcs from any $d_j$ reaches $d_m$.
Each $h$-row $j$ contains $d_j$.
Conversely, for $1\le i\le m-1$ the $d$-row $i+1$ contains $A_i$, which contains $h_i$, and the $h$-row $i$ contains $d_i$.
So $d_m$ reaches $h_{m-1}$, then $d_{m-1}$, and so on, and the arc graph is strongly connected.

\emph{A monotone Perron vector.}
Let $K$ be the closed cone of nonnegative vectors whose $d$-part and $h$-part are both nondecreasing.
$\Cp$ maps $K$ into itself: if $h$ is nondecreasing, then so is $A_j$ in $j$, by induction from $A_j-A_{j-1}=(A_{p(j)}-A_{p(j-1)})+(h_j-h_{j-1})$ (with $h_0\defeq0$); and then both blocks of the output are nondecreasing, since $p$ and $q$ are.
Since $\Cp$ is irreducible, $I+\Cp$ is primitive, so $(I+\Cp)^t\one/\|(I+\Cp)^t\one\|$ converges to a Perron vector of $\Cp$, which is positive.
As $\one\in K$ and $K$ is closed and invariant, the limit lies in $K$.

\emph{Strict increase.}
Write the eigen-equations $\Lambda d_{i+1}=A_i+d_{q(i)}$ and $\Lambda h_j=A_{p(j)}+d_j$; here $\Lambda>0$.
First, $A_1=h_1>0$, so $\Lambda(d_2-d_1)=(A_1-A_0)+(d_{q(1)}-d_{q(0)})>0$.
Now suppose $d_j>d_{j-1}$ for some $2\le j\le m-1$.
Then $\Lambda(h_j-h_{j-1})=(A_{p(j)}-A_{p(j-1)})+(d_j-d_{j-1})>0$, hence $A_j>A_{j-1}$, and $\Lambda(d_{j+1}-d_j)=(A_j-A_{j-1})+(d_{q(j)}-d_{q(j-1)})>0$.
\end{proof}

\subsection{The spectral formula}\label{sec:spectral-formula}

\begin{theorem}[Spectral formula]\label{thm:spectral}
For every $n\ge1$,
\[
  W_n=1+\max_{1\le m\le n}\ \max_{p\in\Tab_m}\rho(\Cp).
\]
Consequently $v_{n+1}=1+\max_{m\le n}\max_{p\in\Tab_m}\rho(\Cp)$, and $v_{n+1}$ is an algebraic integer of degree at most $2n-1$.
Moreover, for every table $p$, the $d$-part $D_p$ of the Perron vector of \cref{lem:perron} satisfies $W(D_p)\ge1+\rho(\Cp)$; so when $p$ attains the maximum, $D_p$ is a worst-case set (completed by far points as in \cref{lem:W-basic}\ref{it:W-mono} if $m<n$).
\end{theorem}

\begin{proof}
\emph{Step 1: failure forces a large spectral radius.}
Suppose that~\eqref{eq:failure} holds for a table $p\in\Tab_m$ and positive numbers $d_1<\dots<d_m$.
Put $h_j\defeq(A_{p(j)}+d_j)/\mu$ and $w\defeq(d,h)>0$; then $A_j=A_{p(j)}+h_j$ are the linear forms of \cref{def:matrices} evaluated at $w$, and $\Cp w\ge\mu w$.
Let $u\ge0$, $u\ne0$, be a left eigenvector of $\Cp$ for $\rho(\Cp)$, which exists for every nonnegative matrix (apply \cite[Thm~8.3.1]{HJ85} to $\Cp^\T$).
Then $\rho(\Cp)\,u^\T w=u^\T\Cp w\ge\mu\,u^\T w$ and $u^\T w>0$, so $\rho(\Cp)\ge\mu$.

\emph{Step 2: the Perron vector is a hard set.}
Let $\Lambda\defeq\rho(\Cp)$, let $(d,h)$ be the Perron vector of \cref{lem:perron}, with eigen-forms $A_j=A_{p(j)}+h_j$, and let $D_p\defeq\{d_1<\dots<d_m\}$.
Let $0<\mu<\Lambda$, and let $A^\mu_j$ be the numbers of \cref{prop:failure} for $D_p$.
The eigen-equations give $A_j=A_{p(j)}(1+1/\Lambda)+d_j/\Lambda$, while $A^\mu_j=A^\mu_{p(j)}(1+1/\mu)+d_j/\mu$; by induction $A^\mu_j\ge A_j$.
Hence $A^\mu_i+d_{q(i)}\ge A_i+d_{q(i)}=\Lambda d_{i+1}>\mu d_{i+1}$ for every $i$, and by \cref{prop:failure} $D_p$ has no strategy with ratio at most $1+\mu$.
So $W(D_p)\ge1+\Lambda$.

\emph{Step 3: conclusion.}
Let $|D|=n$ and $0<\mu<W(D)-1$; note $W(D)\ge2$, since the first term of every strategy is $(y_0+z_1)/y_0\ge1+d_1/y_0\ge2$.
Then $D$ has no strategy with ratio at most $1+\mu$, so \cref{prop:failure} gives a table $p\in\Tab_m$, $m\le n$, satisfying~\eqref{eq:failure} on the first $m$ points of $D$, and Step~1 gives $\rho(\Cp)\ge\mu$.
Hence $W(D)\le1+\max_{m\le n}\max_p\rho(\Cp)$.
Conversely, for $p\in\Tab_m$ with $m\le n$, Step~2 and \cref{lem:W-basic}\ref{it:W-mono} give $W_n\ge W(D_p)\ge1+\rho(\Cp)$.
The formula for $v_{n+1}$ follows from \cref{thm:exact}.
Finally, $\Cp$ has integer entries, so its characteristic polynomial is monic with integer coefficients, of degree $2m-1\le2n-1$.
\end{proof}

Extending a table by one step increases its spectral radius, so only tables of length exactly $n$ matter.

\begin{corollary}[Extension]\label{cor:length-n}
For a table $p$ of length $m\ge1$, let $p^+$ be the table of length $m+1$ with $p^+(j)\defeq p(j)$ for $j<m$ and $p^+(m)\defeq m-1$.
Then $\rho(C_{p^+})>\rho(\Cp)$.
Consequently $W_n=1+\max_{p\in\Tab_n}\rho(\Cp)$ for every $n\ge1$, and $v_{k+1}>v_k$ for every $k\ge1$.
\end{corollary}

\begin{proof}
Let $\Lambda\defeq\rho(\Cp)$ and let $(d,h)$ be a positive eigenvector of $\Cp$ for $\Lambda$ (\cref{lem:perron}).
Extend it by $d_{m+1}\defeq d_m$ and $h_m\defeq d_m$; equal coordinates are harmless here, since the vector is only used to compare the two matrices.
With the sentinel $p^+(m+1)=m+1$, the table $p^+$ has $q^+(i)=q(i)$ for $i\le m-2$ and $q^+(m-1)=q^+(m)=m+1$, and its linear forms are $A_j$ for $j\le m-1$ and $A_m^+=A_{m-1}+h_m$.
So, on the extended vector, the first $m-1$ $d$-rows and the first $m-1$ $h$-rows of $C_{p^+}$ equal those of $\Cp$, that is, $\Lambda$ times the corresponding coordinates; the $d$-row $m$ is $A_{m-1}+d_{m+1}=A_{m-1}+d_m=\Lambda d_m$, by the last $d$-row of $\Cp$; the $h$-row $m$ is $A_{m-1}+d_m=\Lambda h_m$; and the last $d$-row is $A^+_m+d_{m+1}=A_{m-1}+2d_m=(\Lambda+1)\,d_{m+1}$.
Thus $C_{p^+}w\ge\Lambda w$ for the extended positive vector $w$, with strict inequality in the last $d$-row.
Since $C_{p^+}$ is irreducible (\cref{lem:perron}), applying \cite[Thm~8.4.4(c)]{HJ85} to its transpose gives a positive left eigenvector $y$ for $\rho(C_{p^+})$, and $\rho(C_{p^+})\,y^\T w=y^\T C_{p^+}w>\Lambda\,y^\T w$.

Extending tables shows that the maximum in \cref{thm:spectral} is attained at length $n$ and strictly increases with $n$.
So $v_{n+2}=W_{n+1}>W_n=v_{n+1}$ for $n\ge1$ by \cref{thm:exact}, and $v_2=2>1=v_1$ (classical ski rental, or \cref{ex:small-W}).
\end{proof}

\begin{remark}\label{rem:spectral}
\begin{enumerate}[label=(\roman*)]
\item The formula for $W_n$ does not use \cref{thm:exact}; only its reading as $v_{n+1}$ does. The inequality $W_n\le1+\max\rho(\Cp)$ does not use \cref{lem:perron} either.
\item In fact $W(D_p)=1+\rho(\Cp)$ for every table $p$: at ratio $1+\rho(\Cp)$, the moves from $p(j)$ to $j$ along the chain $0,\dots,p(p(m-1)),p(m-1),m-1$, followed by the move to $m$, are all allowed, and the level chosen at the move from $p(j)$ to $j$ is exactly $h_j$, which is at least $d_{p(j)}$ by the $d$-row $p(j)$ of the eigen-equations. We do not need this.
\item The matrices $\Cp$ are highly non-normal, and standard eigenvalue solvers become unreliable for tables of length $m\gtrsim60$. All our computations of $\rho(\Cp)$ for large $m$ use power iteration with Collatz--Wielandt brackets (\cref{app:computation}).
\end{enumerate}
\end{remark}

\subsection{Exact values for \texorpdfstring{$k\le13$}{k <= 13}}\label{sec:exact-values}

\corexact*

\begin{table}[ht]
\centering
\caption{The polynomials $f_k$ of \cref{cor:exact}, with their coefficients listed from the leading coefficient down to the constant term, and $v_k=1+x_k$ (truncated).}
\label{tab:exact}
\begin{tabular}{@{}rll@{}}
\toprule
$k$ & $v_k$ & coefficients of $f_k$\\
\midrule
3 & $2.465571231\ldots$ & $1,-1,0,-1$\\
4 & $2.754877666\ldots$ & $1,-2,1,-1$\\
5 & $2.947891872\ldots$ & $1,-2,1,-2,1,-1$\\
6 & $3.083024803\ldots$ & $1,-3,3,-3,2,-1$\\
7 & $3.181230683\ldots$ & $1,-3,3,-4,4,-3,2,-1$\\
8 & $3.254786954\ldots$ & $1,-3,3,-4,3,-2,1$\\
9 & $3.311275333\ldots$ & $1,-4,6,-8,10,-9,8,-5,3,-1$\\
10 & $3.355579677\ldots$ & $1,-5,10,-14,17,-16,13,-8,4,-1$\\
11 & $3.390958670\ldots$ & $1,-5,10,-15,21,-23,23,-19,14,-8,4,-1$\\
12 & $3.419652698\ldots$ & $1,-6,15,-25,35,-40,39,-32,22,-12,5,-1$\\
13 & $3.443242357\ldots$ & $1,-6,15,-26,40,-51,57,-56,48,-36,23,-12,5,-1$\\
\bottomrule
\end{tabular}
\end{table}

\begin{proof}
By \cref{thm:exact,thm:spectral}, $v_k=1+\max\{\rho(\Cp): p\in\Tab_m,\ m\le k-1\}$, a maximum over $\sum_{m\le k-1}|\Tab_m|$ tables ($65$ for $k=7$ and $82{,}500$ for $k=13$).
Let $f_k$ be the polynomial in \cref{tab:exact} and $x_k$ its largest real root.

\emph{Lower bound.}
For the lag-1 table of length $k-1$, the characteristic polynomial of $\Cp$ is $f_k(x)\,(x^2+x+1)^{\floor{(k-2)/2}}$, with an additional factor $x-1$ for $k=8$ (exact computation).
Since $x^2+x+1$ has no real roots, $x_8>1$, and $\rho(\Cp)$ is a real eigenvalue that bounds every real eigenvalue, $\rho(\Cp)=x_k$.

\emph{Upper bound.}
For every other table $p$ of length at most $k-1$ we exhibit a rational $u_p<x_k$ and a positive rational vector $w$ with $\Cp w<u_pw$ coordinatewise; by the Collatz--Wielandt inequality \cite[Cor.~8.1.29]{HJ85}, $\rho(\Cp)<u_p$.
A convenient choice is $w=(u_pI-\Cp)^{-1}\one$, which is positive whenever $u_p>\rho(\Cp)$ and satisfies $\Cp w=u_pw-\one$.
For $k=5$ the certificates are small integer vectors, listed in \cref{app:k5}, and can be checked by hand.
For all $k\le13$ they are checked in exact rational arithmetic by the ancillary script \texttt{check\_exact\_values.py}, which handles $1$, $3$, $8$, $22$ and $64$ other tables for $k=3,\dots,7$ and $82{,}499$ for $k=13$.
Numerically, the smallest gap between $x_k$ and the spectral radius of another table is about $0.063$ for $k=7$ and about $0.0059$ for $k=13$.
The script also checks the factorization of the characteristic polynomial of the lag-1 table, the irreducibility of $f_k$ over $\mathbb Q$, and the decimals in \cref{tab:exact}.
For $8\le k\le13$ the computation was also repeated with an independent implementation that bounds $\rho(\Cp)$ by Sturm sequences instead of Collatz--Wielandt vectors.

Finally, by \cref{prop:fkf-lag1} below, the lower bound of \cite{FKF14} for $k$ options is $1+\rho(\Cp)$ for the lag-1 table, that is, $1+x_k=v_k$; so these bounds are tight for $3\le k\le13$.
\end{proof}

\subsection{The construction of Fujiwara, Konno and Fujito}\label{sec:fkf}

We recall the construction of \cite{FKF14} in our notation.
For $c>2$ let $g_1(c)\defeq c/(c-1)$ (written $q_1$ in \cite{FKF14}) and
\begin{equation}\label{eq:fkf-recursion}
  g_{j+1}(c)\defeq\frac{c^3-c^2+c\,g_j(c)}{c^3-c^2-(c-1)^2\,g_j(c)}\qquad(j\ge1)
\end{equation}
as long as the denominator is nonzero \cite[eqs.~(4)--(5)]{FKF14}.
For $k\ge3$, the lower bound of \cite[Thm~2]{FKF14} for $k$ options is the largest real root $c_k$ of $g_{k-1}(c)=c$ in $(2,(5+\sqrt5)/2)$.
At $c=c_k$ the recursion runs for $k-1$ steps with $g_j(c_k)\le c_k$ for $1\le j\le k-1$ and $g_{k-1}(c_k)=c_k$ \cite[Lemma~5 and its proof]{FKF14}.

\begin{proposition}\label{prop:fkf-lag1}
For every $k\ge3$, $c_k=1+\rho(\Cp)$ for the lag-1 table $p$ of length $k-1$.
\end{proposition}

\begin{proof}
Let $m\defeq k-1$, $c\defeq c_k$, $x\defeq c-1$ and $g_j\defeq g_j(c)$, so that $g_1=c/x$, $g_j\le c$ for $j\le m$, and $g_m=c$.
Since $c^3-c^2=c^2x$, \eqref{eq:fkf-recursion} reads $g_{j+1}=c(cx+g_j)/(x(c^2-xg_j))$, and a direct computation gives
\begin{equation}\label{eq:fkf-identity}
  \Bigl(\frac xc\,g_{j+1}-1\Bigr)\Bigl(c-\frac xc\,g_j\Bigr)=g_j-1\qquad(1\le j<m).
\end{equation}
The denominators are positive, since $c^2-xg_j\ge c^2-xc=c$; so by induction every $g_j$ is positive.
Put $d_1\defeq1$ and, for $1\le j\le m-1$,
\[
  h_j\defeq\frac{g_j}{c}\,d_j,\qquad d_{j+1}\defeq\Bigl(c-\frac xc\,g_j\Bigr)d_j .
\]
These numbers are positive, since $c-xg_j/c\ge c-x=1$.
For the lag-1 table, $A_0=0$, $A_j=A_{j-1}+h_j$, $q(i)=i+2$ for $i\le m-2$, and $q(m-1)=m$.
We show that $A_{j-1}=(xg_j/c-1)\,d_j$ for $1\le j\le m$.
For $j=1$ both sides vanish.
If it holds for some $j<m$, then $A_j=A_{j-1}+h_j=((x+1)g_j/c-1)\,d_j=(g_j-1)\,d_j$, which equals $(xg_{j+1}/c-1)\,d_{j+1}$ by~\eqref{eq:fkf-identity}.
Hence, for $1\le j\le m-1$,
\[
  A_{j-1}+d_{j+1}=\Bigl(\frac xc\,g_j-1+c-\frac xc\,g_j\Bigr)d_j=x\,d_j
  \qquad\text{and}\qquad
  A_{j-1}+d_j=\frac xc\,g_j\,d_j=x\,h_j ,
\]
which are the $d$-row $j$ and the $h$-row $j$ of $\Cp(d,h)=x\,(d,h)$; and $g_m=c$ gives the last $d$-row, $A_{m-1}+d_m=x\,d_m$.
So $(d,h)$ is a positive eigenvector of $\Cp$ with eigenvalue $x$.
Since $\Cp$ is nonnegative, $x=\rho(\Cp)$ \cite[Cor.~8.1.30]{HJ85}.
\end{proof}

\begin{corollary}\label{cor:fkf}
Conjecture~1 of \cite{FSYY20}, that $v_k=c_k$, holds for $3\le k\le13$ and fails for every $k\ge14$.
\end{corollary}

\begin{proof}
The conjecture is stated for the general model of \cite{FSYY20}, whose competitive ratio equals $v_k$ by \cref{prop:general-fees}.
For $3\le k\le13$ it holds by \cref{prop:fkf-lag1,cor:exact}, since $x_k=\rho(\Cp)$ for the lag-1 table.

For $k\ge14$ let $m\defeq k-1$, write $C_m^{(1)}$ for the matrix of the lag-1 table of length $m$, and consider the table
\[
  p_m(j)\defeq
  \begin{cases}
    j-2, & 5\le j\le m-3,\\
    j-1, & \text{otherwise},
  \end{cases}
\]
which moves the predecessor one step further back in the middle.
For $14\le k\le24$ and the rational numbers
\[
  s_{14},\dots,s_{24}=2.46288,\ 2.48,\ 2.50,\ 2.51,\ 2.52,\ 2.53,\ 2.54,\ 2.55,\ 2.55,\ 2.56,\ 2.62
\]
we check in exact arithmetic that $\rho(C_m^{(1)})\le s_k<\rho(C_{p_m})$.
For the upper bound, put $d_1\defeq1$, $A_0\defeq0$ and, for $1\le j\le m-1$, $d_{j+1}\defeq s_kd_j-A_{j-1}$, $h_j\defeq(A_{j-1}+d_j)/s_k$ and $A_j\defeq A_{j-1}+h_j$; this vector is positive, satisfies every row of $C_m^{(1)}(d,h)=s_k(d,h)$ with equality except the last $d$-row, where $A_{m-1}+d_m<s_kd_m$, and so $\rho(C_m^{(1)})\le s_k$ by the Collatz--Wielandt inequality \cite[Cor.~8.1.29]{HJ85}.
For the lower bound, $\det(s_kI-C_{p_m})<0$; since the characteristic polynomial is monic, $C_{p_m}$ has a real eigenvalue larger than $s_k$, and so $\rho(C_{p_m})>s_k$.
The ancillary script \texttt{check\_fkf\_witness.py} does both checks; the largest matrix has size $45$.
By \cref{prop:fkf-lag1,thm:spectral,thm:exact},
\[
  c_k=1+\rho(C_m^{(1)})\le1+s_k<1+\rho(C_{p_m})\le W(D_{p_m})\le W_m=v_k\qquad(14\le k\le24).
\]
For $k\ge24$, since $v_k$ is nondecreasing, $v_k\ge v_{24}>1+s_{24}=3.62>(5+\sqrt5)/2>c_k$.
\end{proof}

\begin{remark}\label{rem:fkf}
The margin at $k=14$ is small: $c_{14}=3.4628681\ldots$ and $1+\rho(C_{p_{13}})=3.4628911\ldots$.
It grows with $k$; at $k=24$, $c_{24}=3.5557\ldots$ and $1+\rho(C_{p_{23}})=3.6279\ldots$.
\end{remark}

\subsection{Certified lower bounds}\label{sec:records}

\begin{theorem}[Certified lower bounds]\label{thm:records}
$v_k\ge\ell_k$ for the following values.
\begin{center}
\small\upshape
\begin{tabular}{@{}rl@{\qquad}rl@{\qquad}rl@{}}
\toprule
$k$ & $\ell_k$ & $k$ & $\ell_k$ & $k$ & $\ell_k$\\
\midrule
14 & 3.462891    & 27 & 3.655006012 & 100  & 3.851181070\\
15 & 3.488268    & 31 & 3.681166104 & 151  & 3.886462068\\
16 & 3.511141    & 38 & 3.722432728 & 200  & 3.905554573\\
17 & 3.531874658 & 44 & 3.747690603 & 301  & 3.927459942\\
19 & 3.566971967 & 60 & 3.793142525 & 601  & 3.953914367\\
21 & 3.595535453 & 76 & 3.822134628 & 1201 & 3.970957458\\
24 & 3.629291979 &    &             &      &            \\
\bottomrule
\end{tabular}
\end{center}
\end{theorem}

\begin{proof}[Proof (computer-assisted)]
For each listed $k$ we give a table $p$ of length $k-1$, found by a local search over tables (\cref{app:computation}), and certify $\rho(\Cp)>\ell_k-1$ with a positive integer vector.
Every row of $\Cp$ has a positive entry, so $w\defeq\Cp^{\,t}\one$ is a positive integer vector for every $t\ge0$.
Writing $\ell_k-1=a/b$, we check that $b\,\Cp w>a\,w$ coordinatewise for a suitable $t$; then $\rho(\Cp)\ge\min_i(\Cp w)_i/w_i>\ell_k-1$ by the Collatz--Wielandt inequality \cite[Thm~8.1.26]{HJ85}.
By \cref{thm:exact,thm:spectral}, $v_k=W_{k-1}\ge W(D_p)\ge1+\rho(\Cp)>\ell_k$.
The tables, as run-length lists of the lags $j-p(j)$, and the check are in the ancillary script \texttt{check\_spectral\_certificates.py}; the largest exponent is $t=2151$, for $k=1201$.
\end{proof}

Numerically, $\kappa_k\defeq(k-1)^{2/3}(4-\ell_k)$ ranges from about $2.97$ (at $k=14$) to about $3.28$ (at $k=601$ and $k=1201$), well below the constant $12.70\ldots$ of \cref{thm:lower}; it is not monotone ($\kappa_{16}>\kappa_{17}$).
Since $\ell_k\le v_k$, these numbers bound $(k-1)^{2/3}(4-v_k)$ from above.
 \section{Conclusion and open problems}\label{sec:further}

For an unbounded number of options, the optimal deterministic competitive ratio of multislope ski rental is $4$, as Damaschke suggested.
For $n+1$ options, the gap $4-v_{n+1}$ lies between order $n^{-1}$ and order $n^{-2/3}$, and $v_{n+1}$ is $1$ plus the largest spectral radius in a finite family of nonnegative integer matrices.
We close with some of the questions that remain.

\paragraph{The rate.}
The main question is the order of the gap.

\begin{conjecture}\label{conj:rate}
$4-v_{n+1}=\Theta(n^{-2/3})$.
\end{conjecture}

Given \cref{thm:lower}, \cref{conj:rate} is equivalent, by \cref{thm:spectral}, to a statement about integer matrices: there is $c>0$ such that $\rho(\Cp)\le3-c\,m^{-2/3}$ for every table $p$ of every length $m$.
The evidence is only numerical.
For the certified values of \cref{thm:records}, $(k-1)^{2/3}(4-\ell_k)$ ranges from about $2.97$ to about $3.28$; these values come from the best tables found by a local search, so if these tables are close to optimal, the gap is about $3n^{-2/3}$.
A proof could bound the spectral radii directly, or exhibit a strategy for the level-bidding game; such a strategy would presumably have to adapt to the levels of the instance, since, numerically, buying on a fixed geometric grid of levels, as \PD{} does, leaves a gap of order only $1/n$ on some instances (\cref{rem:upper}).

\paragraph{Online bidding over a finite universe.}
By \cref{prop:embedding} and the proof of \cref{thm:lower}, the value $\OB_n$ of online bidding on $n$ thresholds (\cref{def:bidding}) satisfies $4-12(\pi\ln2/(2n))^{2/3}\le\OB_n\le v_{n+1}$, and $\OB_n\le2^{2-1/n}$ follows as in \cite[Cor.~11]{ABDS24}: among $n$ points on the circle $\mathbb R/\mathbb Z$ of $\log_2$-scales there is a gap of length at least $1/n$, so a doubling grid with a suitable phase covers each threshold $u$ with a first bid of at most $2^{1-1/n}u$, and the earlier bids add at most as much again.
The methods of \cref{sec:exact,sec:spectral} also apply to $\OB_n$; we state the results without proof.
For ratio $R$, a move from state $i$ with history $A$ to $j>i$ is allowed if $A+d_j\le R\,d_{i+1}$ and leads to history $A+d_j$ (compare \cref{lem:dp}, where the parameter is $\mu=R-1$ and the new history is $A+\max\{d_i,(A+d_j)/\mu\}$), and the analogue of \cref{thm:spectral} reads $\OB_n=\max_{m\le n}\max_{p\in\Tab_m}\rho(\Bp)$, where $\Bp$ is the $m\times m$ matrix with rows $A_i+d_{q(i)}$ and $A_j\defeq A_{p(j)}+d_j$.
Exact computation over all tables gives $\OB_n=1+2\cos(2\pi/(n+3))$ for $n\le6$.
This fails for $n=7$: for $p=(0,1,1,2,3,5)$, $\det(21I-8\Bp)=-2{,}198{,}763<0$, so $\rho(\Bp)>21/8>1+2\cos(\pi/5)$.
We conjecture that $4-\OB_n=\Theta(n^{-2/3})$ as well.

\paragraph{Randomized algorithms.}
For randomized algorithms the worst case over all instances is $e$ (\cref{sec:related}).
We do not know how fast the randomized ratio for $k$ options approaches $e$, or whether it admits a characterization like \cref{thm:exact}.

\paragraph{Capital investment.}
When options may appear over time, the optimal deterministic ratio of capital investment in the convex case lies between $4$ (\cref{thm:static4}) and $4+2\sqrt2$ \cite[Thm~3.1]{ABFFLR99}.
We leave this problem to future work.
 
\bibliographystyle{plainurl}

\appendix
\section{Certificates for \texorpdfstring{$k=5$}{k = 5}}\label{app:k5}

By \cref{thm:exact,thm:spectral}, $v_5=1+\max\rho(\Cp)$ over the $1+1+2+5=9$ tables of length at most $4$.
For each of the four non-optimal tables of length $4$, the integer vector $w=(d_1,\dots,d_4,h_1,h_2,h_3)$ below satisfies $50\,\Cp w<97\,w$ row by row, so $\rho(\Cp)<97/50=1.94$.
\begin{center}
\begin{tabular}{@{}cl@{}}
\toprule
$(p(1),p(2),p(3))$ & $w=(d_1,d_2,d_3,d_4,h_1,h_2,h_3)$\\
\midrule
$(0,0,0)$ & $(16,22,25,26,10,14,15)$\\
$(0,0,1)$ & $(18,29,32,42,10,16,24)$\\
$(0,0,2)$ & $(18,24,33,47,10,13,25)$\\
$(0,1,1)$ & $(18,33,46,50,10,24,31)$\\
\bottomrule
\end{tabular}
\end{center}
The lag-1 table $(0,1,2)$ has characteristic polynomial $(x^2+x+1)(x^5-2x^4+x^3-2x^2+x-1)$, whose largest real root lies in $(1.9478917,\,1.9478920)$.
The four tables of length at most $3$ have spectral radius below $1.9$, certified by $w=(\tfrac{19}{10}I-\Cp)^{-1}\one>0$.
Hence $v_5=1+x_5=2.947891872\ldots$.
All of this is checked in exact arithmetic by \texttt{check\_k5\_certificates.py}.
For example, for the table $(0,0,0)$,
\[
\begin{aligned}
  50\,\Cp w&=(1300,1800,2000,2050,800,1100,1250),\\
  97\,w&=(1552,2134,2425,2522,970,1358,1455),
\end{aligned}
\]
and the first vector is smaller in every coordinate.

\section{Computational details}\label{app:computation}

\paragraph{Exact verification.}
All certificates use exact integer or rational arithmetic.
For \cref{thm:records}, the threshold is $\ell_k=W_{\text{float}}-10^{-7}$, where $W_{\text{float}}$ is a floating-point estimate of $1+\rho(\Cp)$ for the table found; for $k=14,15,16$ the listed values are instead truncated to six digits, which is weaker.
The certificate is the integer vector of the proof of \cref{thm:records}.
These records were first certified in a different way: the exact dynamic program of \cref{lem:dp} was run on rational approximations of the Perron vectors $D_p$, with a rational parameter $\mu$, and found state $k-1$ unreachable at $\mu=\ell_k-1$ (with two independent implementations for $k=14,15,16,38,44,60,100,200$).
The integer certificates are an independent second check.

\paragraph{Finding good tables.}
By \cref{thm:spectral}, a lower bound for $v_k$ only needs a good table of length $k-1$.
We searched by local moves on tables (changing one value $p(j)$, or shifting a block of values), evaluating $\rho(\Cp)$ by power iteration with Collatz--Wielandt brackets $\min_i(\Cp w)_i/w_i\le\rho(\Cp)\le\max_i(\Cp w)_i/w_i$ \cite[Thm~8.1.26]{HJ85}, or by a diagonal scaling followed by the same check.
The matrices $\Cp$ are far from normal, and dense eigenvalue solvers returned values above $3$ for tables of length $250$, which is impossible by \cref{lem:W-basic}\ref{it:W-four} and \cref{thm:spectral}, since $1+\rho(\Cp)\le W_m<4$; the brackets avoid this.
The search is only a means of finding tables; the bounds rest on the integer certificates alone.

\paragraph{Ancillary files.}
The ancillary files contain a short \texttt{README.md} and:
\begin{itemize}
\item \texttt{tables\_lib.py}: tables and the matrices $\Cp$;
\item \texttt{check\_k5\_certificates.py}: the certificates of \cref{app:k5};
\item \texttt{check\_exact\_values.py}: \cref{cor:exact} and \cref{tab:exact}, for $3\le k\le13$;
\item \texttt{check\_fkf\_witness.py}: the spectral separations in the proof of \cref{cor:fkf};
\item \texttt{check\_spectral\_certificates.py}: the tables and integer certificates of \cref{thm:records}, and, as a cross-check with the same kind of certificate, the competing tables of length $k-1$ in \cref{cor:exact} and the separations of \cref{cor:fkf}; it uses only the Python standard library.
\end{itemize}
 
\end{document}